\documentclass[aps,prc,twocolumn,superscriptaddress]{revtex4-2}

\usepackage{graphicx}

\usepackage{amsmath,amssymb}
\usepackage{xcolor}
\usepackage[colorlinks=true,linkcolor=blue,citecolor=blue,urlcolor=blue]{hyperref}

\newcommand{\snn}{S_{2n}}
\newcommand{\baiso}[1]{$^{#1}$Ba}

\begin{document}

\title{Probing the evolution of deformation beyond $N=90$ and the astrophysical $r$-process through high-precision mass measurements of neutron-rich $^{146-151}$Ba}

\author{S.~Rausch}
\email{simon.s.rausch@jyu.fi}
\affiliation{University of Jyväskylä, Department of Physics, Accelerator Laboratory, Finland}

\author{N.~Ambrosio-Macias}
\affiliation{University of Jyväskylä, Department of Physics, Accelerator Laboratory, Finland}
\author{L.~Canete}
\affiliation{Grand Accélérateur National d'Ions Lourds (GANIL), CEA/DRF-CNRS/IN2P3, Caen, France}
\affiliation{Université de Caen Normandie, Caen, France}
\author{S.~Chinthakayala}
\affiliation{University of Jyväskylä, Department of Physics, Accelerator Laboratory, Finland}
\affiliation{Grand Accélérateur National d'Ions Lourds (GANIL), CEA/DRF-CNRS/IN2P3, Caen, France}
\affiliation{Université de Caen Normandie, Caen, France}
\author{T.~Eronen}
\affiliation{University of Jyväskylä, Department of Physics, Accelerator Laboratory, Finland}
\author{Z.~Ge}
\affiliation{University of Jyväskylä, Department of Physics, Accelerator Laboratory, Finland}
\author{A.~Kankainen}
\email{anu.kankainen@jyu.fi}
\affiliation{University of Jyväskylä, Department of Physics, Accelerator Laboratory, Finland}
\author{I.~Moore}
\affiliation{University of Jyväskylä, Department of Physics, Accelerator Laboratory, Finland}
\author{M.~Reponen}
\affiliation{University of Jyväskylä, Department of Physics, Accelerator Laboratory, Finland}
\author{A.~Roger}
\affiliation{University of Jyväskylä, Department of Physics, Accelerator Laboratory, Finland}
\author{P.~Shaheen Parvez}
\affiliation{University of Jyväskylä, Department of Physics, Accelerator Laboratory, Finland}
\affiliation{GSI Helmholtzzentrum f\"ur Schwerionenforschung GmbH, 64291 Darmstadt, Germany}
\author{V.A.~Virtanen}
\affiliation{University of Jyväskylä, Department of Physics, Accelerator Laboratory, Finland}
\affiliation{Grand Accélérateur National d'Ions Lourds (GANIL), CEA/DRF-CNRS/IN2P3, Caen, France}
\author{M.~Winter}
\affiliation{University of Jyväskylä, Department of Physics, Accelerator Laboratory, Finland}

\date{\today}

\begin{abstract}
The atomic masses of neutron-rich isotopes $^{146-151}$Ba ($Z=56$, $N=90$\, - \,$95$) have been measured with the JYFLTRAP double Penning trap mass spectrometer at the IGISOL facility, employing the phase-imaging ion-cyclotron-resonance (PI-ICR) technique. The mass excess of $^{151}$Ba was determined with a Penning trap for the first time. Its value of $-44\,954(16)$\,keV is $14$\,keV lower than the extrapolation of the Atomic Mass Evaluation 2020 (AME20), with a precision improved by a factor of 25, and agrees with a recent independent time-of-flight measurement by the TITAN collaboration. The masses of $^{146-150}$Ba were measured with uncertainties of $\leq 2.5$\,keV. While the results for $^{147}$Ba, $^{149}$Ba and $^{150}$Ba agree with the AME20 values within $2\,\sigma$, statistically significant deviations of $-20.1(22)$\,keV ($9\,\sigma$) for $^{146}$Ba and $+9.1(21)$\,keV ($4.4\,\sigma$) for $^{148}$Ba were found. The new mass values establish the two-neutron separation energies of the barium chain with keV precision up to $N=94$ and extend them to $N=95$, with their evolution being best described by the SV-min parametrization of the Skyrme energy-density functional. The $\snn$ values decrease monotonically, with a slope that steepens from $N=93$ onwards, indicating that the pronounced shape evolution of this region is not reflected in the two-neutron separation energies. The new masses are used to evaluate the $^{150}$Ba$(n,\gamma)^{151}$Ba reaction rate, which is relevant for modeling the formation of the rare-earth abundance peak and the production of europium in the astrophysical rapid neutron capture process. Its mass-related uncertainty is reduced from a factor of 5 to about $\pm4\%$, well below the spread of the statistical-model predictions.
\end{abstract}

\maketitle

\section{Introduction}
\label{sec:intro}

Two dominant processes are responsible for the formation of elements heavier than iron, the slow ($s$) and the rapid ($r$) neutron capture process \cite{Arcones2023}. The $r$-process produces the heaviest elements in nature, such as gold and uranium, as well as the most neutron-rich isotopes \cite{Horowitz2019,Cowan2021}. Its reaction path and the resulting abundance pattern depend on the properties of the involved nuclei, in particular on neutron-capture rates, $\beta$-decay half-lives, and nuclear masses \cite{Cowan2021,Mumpower2016}. Nuclear masses, for example, determine the neutron-capture $Q$ values and thus the neutron-capture and photodisintegration rates \cite{Mumpower2016}. Sensitivity studies have quantified the impact of individual masses on the calculated $r$-process abundances \cite{Mumpower2016,Mumpower2015,Mumpower2015JPG}, and have identified the neutron-rich lanthanide region as particularly influential for the formation of the rare-earth abundance peak at $A\approx160$\mbox{--}$165$ \cite{Mumpower2012,Surman1997,Orford2018PRL}.

While the main $r$-process abundance peaks originate from neutron shell closures at $N=50$, $82$, and $126$, the origin of the rare-earth peak is not related to a major shell closure. Instead, it has been attributed to a possible sub-shell closure, or to changes of nuclear structure, e.g.\ an onset of deformation, which causes material to accumulate in the $A\approx160$ region during the freeze-out, i.e.\ at the end of the $r$-process when the neutron flux has dropped and the accumulated neutron-rich nuclei decay back towards stability \cite{Mumpower2012,Surman1997}. Precision mass measurements in this region therefore serve two purposes; they provide direct input for $r$-process network calculations and also benchmark the mass models used for the nuclei that remain experimentally inaccessible \cite{Vilen2018,Vilen2020,Jaries2024}.

In the heavier isotopic chains of this region, an onset of strong quadrupole deformation is well established from the sharp decrease of the excitation energies of the first $2^+$ states around $N\approx90$ \cite{NNDC}, and is reflected as a kink in the two-neutron separation energies $\snn$ around $N=90$\mbox{--}$93$ \cite{Jaries2025}. Interestingly, this kink appears to shift to higher neutron numbers with decreasing proton number $Z$, occurring around $N\approx90$ in Pr but at $N=93$ in Ce and La \cite{Jaries2025,Liu2026,Kimura2026}. The barium isotopes ($Z=56$), as the next chain towards lower $Z$, are therefore the natural candidate to test whether this trend continues. However, no such kink has been observed within the experimentally known barium masses, which in AME20 extend only up to $^{150}$Ba ($N=94$). In addition, the barium isotopes around $^{144,146}$Ba exhibit some of the strongest octupole correlations known in the nuclear chart \cite{Phillips1986,Bucher2016,Bucher2017}. Energy-density-functional calculations predict the octupole deformation $\beta_3$ to vanish around $A=148$\mbox{--}$150$ while the quadrupole deformation $\beta_2$ keeps increasing \cite{Cao2020}. Additionally, symmetry-conserving configuration-mixing calculations indicate increasingly quadrupole-deformed ground states with a persisting octupole character up to $^{150}$Ba \cite{Lica2018}. High-precision mass measurements extending beyond $N=92$ are needed to study whether these changes in nuclear structure manifest themselves in the binding energies. For the $r$-process, the masses of $^{149-151}$Ba have moreover been identified as influential in sensitivity studies \cite{Mumpower2016}.

The literature mass values of the neutron-rich barium isotopes of the Atomic Mass Evaluation 2020 (AME20) \cite{AME2020,AME2020II} are mostly based on measurements with the Canadian Penning Trap (CPT) mass spectrometer at Argonne National Laboratory \cite{Savard2006}, later operated at the CARIBU facility \cite{Orford2018thesis,Orford2020PIICR}, and on isochronous mass spectrometry at the FRS-ESR facility at GSI \cite{Knoebel2008,Sun2008,Knoebel2016}. Several discrepancies exist between the results of these two setups. As evaluated in AME20, the two CPT measurements of $^{146}$Ba \cite{Savard2006,Orford2018thesis} deviate from each other by $75(22)$\,keV and the storage-ring results for $^{146}$Ba \cite{Knoebel2008,Sun2008} and $^{149,150}$Ba \cite{Knoebel2016} deviate from the CPT values by up to 1.6\,MeV. Additionally, the mass of $^{147}$Ba relies on a single CPT measurement with an uncertainty of about 20\,keV \cite{Savard2006} and the precise CPT values for $^{148-150}$Ba have not yet been published in a peer-reviewed journal but only reported in a PhD thesis \cite{Orford2018thesis}. The mass of $^{151}$Ba had not been measured at all at the time of this experiment and the AME20 extrapolation carried an uncertainty of 400\,keV \cite{AME2020}. During the present analysis, first mass values for $^{151}$Ba and $^{152}$Ba were obtained with a multi-reflection time-of-flight mass spectrometer (MR-ToF-MS) by the TITAN collaboration at TRIUMF with uncertainties of 22 and 38\,keV, respectively \cite{Yeh2026}, and the mass of $^{149}$Ba was remeasured with an MR-ToF-MS at RIKEN \cite{Kimura2026}.

In this article, we report high-precision Penning-trap mass measurements of $^{146-151}$Ba performed with the JYFLTRAP double Penning trap mass spectrometer \cite{Eronen2012} at the Ion Guide Isotope Separator On-Line (IGISOL) facility \cite{Moore2013}, including the first Penning-trap mass measurement of $^{151}$Ba, whose mass was based on extrapolation only in AME20. In Sec.\,\ref{sec:method} the experimental method is described whereas Sec.\,\ref{sec:results} presents the results and compares them with previous measurements. Finally, Sec.\,\ref{sec:discussion} discusses the consequences for the evolution of nuclear structure in the barium chain and for the astrophysical $r$-process.

\section{Experimental method}
\label{sec:method}

The measurements were performed at the IGISOL facility of the University of Jyväskylä. The neutron-rich barium isotopes were produced via proton-induced fission using a $25$-MeV proton beam delivered by the K130 cyclotron \cite{K130} on a 15\,mg/cm$^2$ $^{\mathrm{nat}}$U target. For $^{146}$Ba and $^{147}$Ba, a proton-beam current of only $3\,\mu$A was used as the production rates were high and the ion current had to be limited to avoid overfilling the traps. For the more exotic $^{148-151}$Ba isotopes, the maximum available current of $20\,\mu$A was employed. After production, the fission fragments were thermalized in a helium-filled gas cell at a pressure of about 250\,mbar, from which they were extracted, predominantly as singly-charged ions, and guided by a sextupole ion guide (SPIG) \cite{Karvonen2008} towards the mass separator. The ions were accelerated to an energy of $30q$\,keV and subsequently mass-separated with respect to their mass-to-charge ratio $A/q$ using a $55^{\circ}$ dipole magnet with a typical mass resolving power of $M/\Delta M \approx 500$ \cite{Nesterenko2021}. The quasi-continuous beam of the selected isobars was then accumulated, cooled, and bunched in a helium-filled radio-frequency quadrupole (RFQ) cooler-buncher \cite{Nieminen2001,Virtanen2025RFQ}.

To minimize mass-dependent systematic effects in the measured frequency ratios, isobaric $^{146}$Nd$^+$ and $^{147-150}$Sm$^+$, produced with a local glow-discharge ion source at the offline ion source station \cite{VILEN2020source}, were used as references. For $^{151}$Ba, radioactive $^{151}$Nd$^+$ ions were used.

The cooled and bunched ions were injected into the JYFLTRAP double Penning trap mass spectrometer \cite{Eronen2012}, located in a 7-T superconducting solenoid. In the first, gas-filled purification trap, the ions of interest were separated with the mass-selective buffer-gas cooling technique \cite{Savard1991}, with a typical mass resolving power of around $10^5$. The purified ion samples were then transferred to the second precision trap, where the atomic mass $M$ of a nuclide was determined by measuring the cyclotron frequency
\begin{equation}
\nu_c = \frac{1}{2\pi}\frac{q}{m}B ,
\label{eq:nuc}
\end{equation}
of the ion with charge $q$ and mass $m$ in the magnetic field $B$ of the trap. The magnetic field was calibrated by measuring the cyclotron frequency $\nu_{c,\mathrm{ref}}$ of a well-known reference ion. For singly charged ions, the atomic mass of the nuclide of interest was obtained from the measured frequency ratio $r = \nu_{c,\mathrm{ref}}/\nu_{c}$ via
\begin{equation}
M = r\,(M_{\mathrm{ref}} - m_e) + m_e ,
\label{eq:ratio}
\end{equation}
where $M_{\mathrm{ref}}$ is the atomic mass of the reference nuclide and $m_e$ the electron mass. The reference masses were taken from AME20 \cite{AME2020}. Electron binding energies were neglected as they are on the order of a few eV.

\begin{figure}[tbp]
\includegraphics[width=\linewidth]{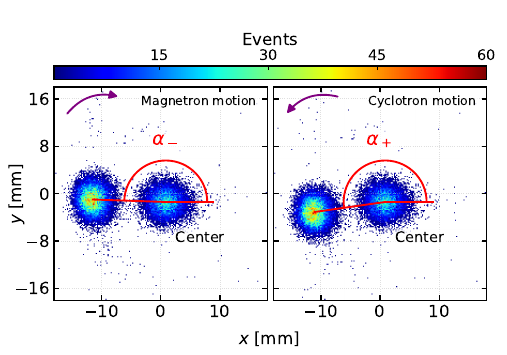}
\caption{\label{fig:piicr}Projection of the radial ion motion onto the position-sensitive detector in a PI-ICR measurement of the reference $^{151}$Nd$^+$ ion for a phase accumulation time of $t_{\mathrm{acc}} = 107$\,ms. Left: magnetron phase image. Right: cyclotron phase image. In both panels the center spot, obtained by damping the radial motions, is also shown. The cyclotron frequency is determined from the phase accumulation time and the difference of the two phase angles, $\alpha_{+}-\alpha_{-}$, measured with respect to the center spot, according to Eq.\,\eqref{eq:piicr}.}
\end{figure}

The cyclotron frequencies were measured with the phase-imaging ion-cyclotron-resonance (PI-ICR) technique \cite{Eliseev2013,Eliseev2014}, which is in routine use at JYFLTRAP \cite{Nesterenko2018,Nesterenko2021}. In this method, the radial ion motion is projected onto a position-sensitive microchannel-plate detector after a phase accumulation time $t_{\mathrm{acc}}$. This is done for both the magnetron and the cyclotron motion and additionally once by damping the motions into a center spot for the position reference (see Fig.\,\ref{fig:piicr}). The cyclotron frequency is obtained from the phase accumulation time and the angle between the two phase images, given by their polar angles $\alpha_{+}$ and $\alpha_{-}$ with respect to the center spot,
\begin{equation}
\nu_c = \frac{(\alpha_{+}-\alpha_{-}) + 2\pi (n_{+}+n_{-})}{2\pi\, t_{\mathrm{acc}}},
\label{eq:piicr}
\end{equation}
where $n_{+}$ and $n_{-}$ are the numbers of complete revolutions of the reduced cyclotron and the magnetron motion during $t_{\mathrm{acc}}$ \cite{Eliseev2014}. Phase accumulation times between $t_{\mathrm{acc}} = 107$\,ms (\baiso{151}) and $800$\,ms (\baiso{147}) were employed (see Table\,\ref{tab:ba} for the individual values), chosen such that potential isobaric contaminants could be resolved and systematic shifts due to unresolved contaminants were avoided. To minimize the possibility of misidentification of an isotope, all cases were measured with two different accumulation times, with the exception of $^{151}$Ba, where the limited time and low production cross section did not allow for a second accumulation time. The frequency ratio of each nuclide was determined from multiple individual runs, interleaving the ion of interest and the reference to account for temporal drifts of the magnetic field.

Count-rate related frequency shifts, caused by ion-ion interactions of simultaneously stored ions, were investigated with a $Z$-class analysis \cite{Kellerbauer2003} individually for each data set. The frequency ratios were extracted separately for bunches containing exactly one, exactly two, up to a maximum of five detected ions per bunch, and the analysis was then restricted to the count-rate classes for which the results were mutually consistent. Depending on the data set, this corresponded to an upper limit of three to five detected ions allowed per bunch.

After a quench of the superconducting solenoid of JYFLTRAP in April 2024, the magnet was re-energized and re-aligned with respect to the trap. Temporal fluctuations of the magnetic field were determined by measuring stable K, Rb and Cs isotopes for more than 7\,days in total. This resulted in an uncertainty contribution of $\delta B/B = 3.70\times10^{-12}\,\mathrm{min}^{-1}\times \Delta t$, where $\Delta t$ is the time between the two adjacent reference measurements. This updated value is of the same order of magnitude as the one determined before the quench \cite{Nesterenko2021}.

Further systematic uncertainties due to imperfect ion-motion projection, magnetic-field inhomogeneities, and trap alignment were taken into account as described in Refs.\,\cite{Nesterenko2018,Nesterenko2021}. As a result of the mass-doublet configuration, their contribution to the final frequency-ratio uncertainties is at the $10^{-11}$ level and thus negligible compared to the statistical uncertainties. The inner and outer errors of the weighted mean of the frequency ratios were compared via the Birge ratio \cite{Birge1932}, and the larger of the two was adopted as the final statistical uncertainty. No isomeric states are known either in the studied nuclides or their isobaric references that could have affected the measurements \cite{NUBASE2020}.

\section{Results}
\label{sec:results}

Table\,\ref{tab:ba} summarizes the measured cyclotron-frequency ratios and the corresponding mass excess values. The listed uncertainties of the frequency ratios contain the statistical and systematic uncertainty contributions discussed in Sec.\,\ref{sec:method}. For the statistical uncertainty, the Birge ratios \cite{Birge1932} are below unity for all cases and therefore the inner error was adopted as the final statistical uncertainty. The final frequency ratios were determined with relative precisions between $1.8\times10^{-9}$ and $1.2\times10^{-7}$, corresponding to mass uncertainties of $1.3$\mbox{--}$16$\,keV. These mass uncertainties include the AME20 uncertainties of the reference masses, which dominate for $^{146-148}$Ba. In the following, the results are discussed for each isotope.

\begingroup
\begin{table*}[tbp]
\caption{\label{tab:ba}Results for the neutron-rich barium isotopes: Neutron number $N$, half-life $T_{1/2}$ \cite{NUBASE2020}, reference nuclide, phase accumulation time(s) $t_{\mathrm{acc}}$, measured cyclotron-frequency ratio $r=\nu_{c,\mathrm{ref}}/\nu_c$, mass-excess value ME of this work, the AME20 value \cite{AME2020}, and the difference $\Delta = \mathrm{ME_{this\ work}} - \mathrm{ME_{AME20}}$. The symbol \# marks an extrapolated, non-experimental AME20 value.}
\begin{ruledtabular}
\begin{tabular}{rrrrcll@{\hspace{2mm}}l@{\hspace{2mm}}l}
Nuclide & $N$ & $T_{1/2}$ (ms) & Ref. & $t_{\mathrm{acc}}$ (ms) & \multicolumn{1}{c}{$r=\nu_{c,\mathrm{ref}}/\nu_c$} & \multicolumn{2}{c}{ME (keV)} & \multicolumn{1}{c}{$\Delta$ (keV)} \\
\cline{7-8}
 & & & & & & \multicolumn{1}{c}{this work} & \multicolumn{1}{c}{AME20} & \\
\hline
$^{146}$Ba & 90 & 2150(40) & $^{146}$Nd & 713, 794 & 1.000\,118\,010\,1(18) & $-64\,886.4$(13) & $-64\,866.3$(18) & $-20.1(22)$ \\
$^{147}$Ba & 91 &  893(1)  & $^{147}$Sm & 748, 800 & 1.000\,138\,624\,9(27) & $-60\,295.2$(13) & $-60\,264$(20)  & $-31(20)$ \\
$^{148}$Ba & 92 &  620(5)  & $^{148}$Sm & 389, 425 & 1.000\,158\,223\,3(50) & $-57\,535.9$(14) & $-57\,544.9$(15) & $+9.1(21)$ \\
$^{149}$Ba & 93 &  349(4)  & $^{149}$Sm & 191, 226 & 1.000\,175\,260\,8(93) & $-52\,824.6$(17) & $-52\,830.6$(25) & $+6.0(31)$ \\
$^{150}$Ba & 94 &  258(5)  & $^{150}$Sm & 170, 220 & 1.000\,194\,449(16) & $-49\,897.2$(25) & $-49\,889.8$(57) & $-7.4(62)$ \\
$^{151}$Ba & 95 &  167(5)  & $^{151}$Nd & 107 & 1.000\,184\,87(12) & $-44\,954$(16) & $-44\,940$(400)\# & $-14(400)$ \\
\end{tabular}
\end{ruledtabular}
\end{table*}
\endgroup

\begin{figure}[tbp]
\includegraphics[width=\linewidth]{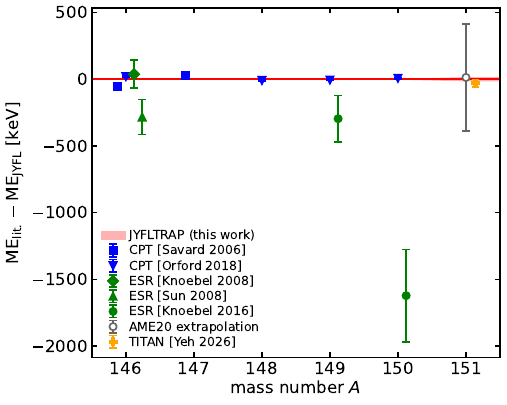}
\caption{\label{fig:comparison}Differences of the literature mass-excess values of $^{146-151}$Ba to the results of this work. The red band indicates the $1\,\sigma$ uncertainty of the JYFLTRAP values. Shown are the individual CPT (blue) \cite{Savard2006,Orford2018thesis} and FRS-ESR (green) \cite{Knoebel2008,Sun2008,Knoebel2016} input values as compiled in AME20 \cite{AME2020}, as well as the AME20 extrapolation for $^{151}$Ba (black) and the recent MR-ToF-MS measurement at TITAN (orange) \cite{Yeh2026}. Data points at the same mass number are slightly offset horizontally for clarity.}
\end{figure}

\paragraph*{\textbf{\textup{$^{146}$Ba:}}} Our mass excess, $-64\,886.4(13)$\,keV, agrees with the CPT value of Ref.\,\cite{Orford2018thesis} to within $0.3(21)$\,keV, but is $20.1(22)$\,keV ($9\,\sigma$) lower than the AME20 value, which is based solely on that measurement \cite{Orford2018thesis,AME2020}. The discrepancy originates from an internal inconsistency of Ref.\,\cite{Orford2018thesis}. For the mass doublet $^{146}$Ba$^{2+}/\mathrm{C_6H_6^+}$, Ref.\,\cite{Orford2018thesis} lists a cyclotron-frequency ratio of $0.934\,887\,856(12)$ together with a mass-excess value of $-64\,886.1(17)$\,keV. Converting the frequency ratio with the atomic mass of C$_6$H$_6$ yields $-64\,866.2$\,keV, which reproduces the AME20 value but differs by $19.9$\,keV from the mass excess given in the same row. The mass excess, and not the frequency ratio, is the final result of Ref.\,\cite{Orford2018thesis}. Its Fig.\,6-5 shows the difference to the earlier CPT value of Ref.\,\cite{Savard2006} as about $+55$\,keV, which corresponds to the tabulated mass excess ($+55.3$\,keV) and not to the converted frequency ratio ($+75.2$\,keV). The AME20 value, evaluated from the frequency ratio, is therefore too high by about $20$\,keV, and we suggest the re-evaluation of the $^{146}$Ba value.

The older measurements of $^{146}$Ba scatter considerably around our value. The earlier CPT measurement of Savard \textit{et al.}\ \cite{Savard2006}, $\mathrm{ME} = -64\,941.4(221)$\,keV, is $55.0(221)$\,keV more bound than our result, a deviation of $2.5\,\sigma$, and differs by the same amount from the later CPT value. Ref.\,\cite{Orford2018thesis} attributes this difference to a frequency shift caused by nearby contamination in the earlier TOF-ICR data. Of the two storage-ring values, the FRS-ESR result of Ref.\,\cite{Knoebel2008}, $\mathrm{ME}=-64\,849(104)$\,keV, agrees with our value ($0.4\,\sigma$), whereas the result of Ref.\,\cite{Sun2008}, $\mathrm{ME}=-65\,170(131)$\,keV, deviates by $284(131)$\,keV ($2.2\,\sigma$).

\paragraph*{\textbf{\textup{$^{147}$Ba:}}} For $^{147}$Ba, our result improves the precision by a factor of 15. Previously, its mass was known only from the early CPT measurement of Ref.\,\cite{Savard2006,AME2020} with an uncertainty of about 20\,keV. Our value, $-60\,295.2(13)$\,keV, is $31(20)$\,keV more bound, a deviation of $1.6\,\sigma$.

\paragraph*{\textbf{\textup{$^{148}$Ba:}}} $^{148}$Ba is the only case with a significant deviation from the CPT measurement of Ref.\,\cite{Orford2018thesis}, on which the AME20 value is based \cite{AME2020}. Our value, $-57\,535.9(14)$\,keV, is $9.1(21)$\,keV ($4.4\,\sigma$) less bound. Possible origins of this deviation are discussed below.

\paragraph*{\textbf{\textup{$^{149}$Ba:}}} For $^{149}$Ba, our value agrees with the CPT-based AME20 value \cite{Orford2018thesis,AME2020} within $2.0\,\sigma$ and with a recent MR-ToF-MS measurement at RIKEN within $0.4\,\sigma$. Our mass excess, $-52\,824.6(17)$\,keV, is $6.0(31)$\,keV less bound and more precise than the AME20 value. The RIKEN value, $-52\,821.5(84)$\,keV, was obtained with $^{149}$Ba as a control nuclide in a study of $^{149}$La \cite{Kimura2026}. The FRS-ESR value \cite{Knoebel2016}, $\mathrm{ME}=-53\,120.3(1751)$\,keV, is $296(175)$\,keV more bound than our value, corresponding to $1.7\,\sigma$ of the storage-ring uncertainty.

\paragraph*{\textbf{\textup{$^{150}$Ba:}}} For $^{150}$Ba, our value confirms the CPT result and contradicts the storage-ring value. Our mass excess, $-49\,897.2(25)$\,keV, agrees with the AME20 value, which also stems from the CPT thesis result \cite{Orford2018thesis,AME2020}, within $1.2\,\sigma$ and improves the precision by more than a factor of two. The FRS-ESR result \cite{Knoebel2016}, $\mathrm{ME}=-51\,520(346)$\,keV, is $1\,623(346)$\,keV ($4.7\,\sigma$) more bound than our value, which indicates that the storage-ring values of Ref.\,\cite{Knoebel2016} carry a systematic uncertainty beyond the quoted one.

The storage-ring deviations are most likely caused by the mass calibration. For isochronous mass spectrometry in a storage ring the revolution time is converted into a mass through a calibration that is strictly valid only within a narrow $m/q$ window around the isochronicity setting of the ring \cite{Knoebel2016}. Both affected isotopes lie at the neutron-rich edge of the covered range, and their deviations from the Penning-trap values share the same sign and grow with mass number, from $296(175)$\,keV at $A=149$ to $1\,623(346)$\,keV at $A=150$, as expected for a calibration extrapolated beyond its validated range rather than for a statistical fluctuation. The same consideration applies to the $^{146}$Ba value of Ref.\,\cite{Sun2008}. It is the heaviest of the nuclides measured in that work, while the heaviest calibration mass used there is $^{143}$Cs, so that the $^{146}$Ba value rests on a calibration extrapolated by three mass units.

The origin of the $^{148}$Ba deviation remains open. Expressed as a relative frequency-ratio deviation, it amounts to $6.6\times10^{-8}$. For comparison, current CPT PI-ICR measurements adopt a systematic uncertainty of $3\times10^{-9}$ covering electric-field instabilities, ion-ion interactions and the non-circular projection \cite{Ray2025}, which the observed deviation exceeds by more than an order of magnitude. Among the effects characterized at the CPT after the completion of Ref.\,\cite{Orford2018thesis}, only drifts of the trapping potential prior to the 2022 upgrade of the voltage supply reach a comparable size, up to $\approx1\times10^{-7}$, or $\approx14$\,keV at $A=148$, in extreme cases \cite{Ray2025}. Additionally, the angular dependence introduced by the non-circular projection onto the detector contributes at most $\approx8\times10^{-8}$ ($\approx11$\,keV), and only if the ion of interest and the calibrant are measured at opposite positions on the projection ellipse. However, the corresponding angles are not documented for the barium data sets \cite{Ray2025}. A new measurement of $^{148}$Ba with the current correction scheme would settle the question.

\paragraph*{\textbf{\textup{$^{151}$Ba:}}} For $^{151}$Ba, our measurement reduces the mass uncertainty from 400 to 16\,keV and confirms both the AME20 extrapolation and the recent TITAN value. It is the first direct measurement of this mass in a Penning trap. In total, 33 $^{151}$Ba$^{+}$ ions were detected, corresponding to a rate of about one ion per 61 minutes. This rate is consistent with the observed rates of the other barium isotopes and the expected production cross section. Although this case was measured with only a single accumulation time, the consistent production rate, the measured frequency, and the absence of any alternative isotope or molecule matching this frequency allow for an unambiguous identification of the ions as $^{151}$Ba$^+$. The determined value, $-44\,954(16)$\,keV, agrees with the AME20 extrapolation of $-44\,940(400)$\,keV \cite{AME2020} and is within $1.0\,\sigma$ of the MR-ToF-MS value from TITAN, $-44\,982(22)$\,keV \cite{Yeh2026}. Our measurement yields the most precise value to date. The TITAN results for $^{149}$Ba and $^{150}$Ba likewise agree with the present values, within $0.4\,\sigma$ and $0.1\,\sigma$, respectively \cite{Yeh2026}.

\section{Discussion}
\label{sec:discussion}

\subsection{Evolution of the two-neutron separation energies}
\label{sec:s2n}

\begin{figure}[tbp]
\includegraphics[width=\linewidth]{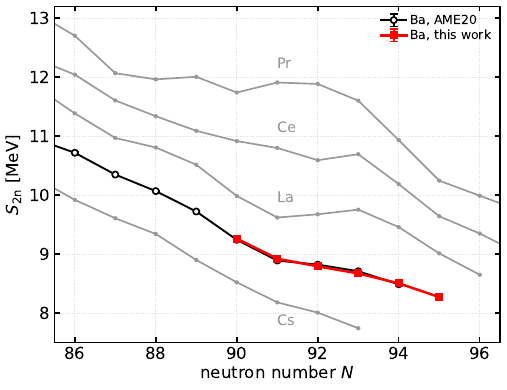}\\[1ex]
\includegraphics[width=\linewidth]{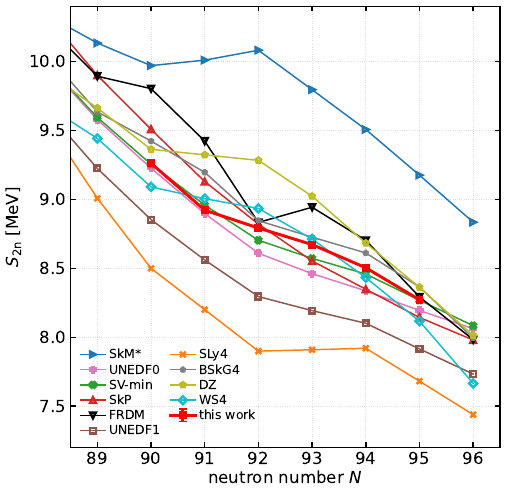}
\caption{\label{fig:s2n}(a) Two-neutron separation energies $\snn$ of the barium isotopes from this work (red squares) compared with the AME20 values \cite{AME2020II} (black circles). The neighboring isotopic chains are shown in gray for comparison. They are based on AME20, except for the lanthanum chain, for which the more recent values of Ref.\,\cite{Jaries2025} are adopted together with the revised $^{149}$La mass of Refs.\,\cite{Liu2026,Kimura2026}. Note that the experimental uncertainties are smaller than the symbol size on this scale. (b) Comparison of the experimental $\snn$ values with the predictions of the FRDM \cite{FRDM2012}, the Skyrme energy-density functionals SkM$^*$ \cite{SkM}, SkP \cite{SkP}, SV-min \cite{SVmin}, UNEDF0 \cite{UNEDF0}, UNEDF1 \cite{UNEDF1}, and SLy4 \cite{SLy4}, the BSkG4 model \cite{BSkG4}, the Duflo\,-\,Zuker mass formula \cite{DufloZuker}, and the WS4 model \cite{WS4}.}
\end{figure}

\begin{table}[tbp]
\caption{\label{tab:sep}Neutron separation energies $S_n$, two-neutron separation energies $\snn$, and local slopes $\Delta\snn = \snn(N)-\snn(N-1)$ of the neutron-rich barium isotopes derived from the mass values of this work. The values at $N=90$ and $91$ additionally use the AME20 masses of $^{144,145}$Ba \cite{AME2020II}. All values are given in keV.}
\begin{ruledtabular}
\begin{tabular}{lccrr}
Nuclide & $N$ & \multicolumn{1}{c}{$S_n$} & \multicolumn{1}{c}{$\snn$} & \multicolumn{1}{c}{$\Delta\snn$} \\
\hline
$^{146}$Ba & 90 & 5\,441.5(86) & 9\,261.9(73)  & \\
$^{147}$Ba & 91 & 3\,480.2(18) & 8\,921.7(86)  & $-340(11)$ \\
$^{148}$Ba & 92 & 5\,311.9(19) & 8\,792.1(19)  & $-130(9)$ \\
$^{149}$Ba & 93 & 3\,360.1(22) & 8\,672.0(22)  & $-120.1(29)$ \\
$^{150}$Ba & 94 & 5\,143.9(30) & 8\,504.0(29)  & $-168.0(36)$ \\
$^{151}$Ba & 95 & 3\,128(17)   & 8\,272(16)    & $-232(17)$ \\
\end{tabular}
\end{ruledtabular}
\end{table}

\begin{table}[tbp]
\caption{\label{tab:models}Comparison of global mass models and energy-density functionals with the experimental results of this work. Given are the root-mean-square deviations of the predicted two-neutron separation energies over $N=90$\mbox{--}$95$, $\mathrm{rms}(\snn)$, of the predicted local slopes over $N=93$\mbox{--}$95$, $\mathrm{rms}(\Delta\snn)$, of the predicted one-neutron separation energies, $\mathrm{rms}(S_n)$, and of the predicted mass excesses, $\mathrm{rms}(\mathrm{ME})$ over $N=90$\mbox{--}$95$. All values are given in keV and the models are ordered by $\mathrm{rms}(\snn)$.}
\begin{ruledtabular}
\begin{tabular}{lrrrr}
Model & \multicolumn{1}{c}{$\mathrm{rms}(\snn)$} & \multicolumn{1}{c}{$\mathrm{rms}(\Delta\snn)$} & \multicolumn{1}{c}{$\mathrm{rms}(S_n)$} & \multicolumn{1}{c}{$\mathrm{rms}(\mathrm{ME})$}\\
\hline
SV-min \cite{SVmin}               &   60 &  40 &  41 & 2059\\
WS4 \cite{WS4}                    &  121 & 100 &  69 &  119\\
UNEDF0 \cite{UNEDF0}              &  138 &  60 & 198 &  451\\
BSkG4 \cite{BSkG4}                &  146 &  32 & 109 &  243\\
SkP \cite{SkP}                    &  163 &  89 & 187 &  173\\
Duflo\,-\,Zuker \cite{DufloZuker} &  309 & 138 & 201 &  526\\
FRDM \cite{FRDM2012}              &  360 & 192 & 230 &  549\\
UNEDF1 \cite{UNEDF1}              &  421 &  53 & 279 & 1709\\
SLy4 \cite{SLy4}                  &  727 & 128 & 356 & 5503\\
SkM$^*$ \cite{SkM}                & 1035 & 131 & 547 & 2342\\
\end{tabular}
\end{ruledtabular}
\end{table}

The one-neutron and two-neutron separation energies derived from the new mass values are listed in Table\,\ref{tab:sep}, together with the local slopes $\Delta\snn = \snn(N)-\snn(N-1)$. The values for $N=92$\mbox{--}$95$ are derived entirely from masses measured in this work, while those for $N=90$ and $91$ additionally use the AME20 masses of $^{144}$Ba and $^{145}$Ba \cite{AME2020II}. The $\snn$ curve of the barium chain is thereby established with keV precision up to $N=94$ and extended to $N=95$.

The two-neutron separation energies of the Ba isotopes illustrated in Fig.\,\ref{fig:s2n} show a steeper decrease up to $N=91$, followed by a flatter trend at $N=92$\mbox{--}$93$ and another steepening at $N=94$, which becomes even more pronounced at $N=95$. This behavior is qualitatively different from that of the neighboring heavier chains. In La, Ce, and Pr the onset of quadrupole deformation manifests itself as a local flattening, or even a bump, of the $\snn$ curve around $N\approx90$\mbox{--}$93$ (see Fig.\,\ref{fig:s2n}(a) and Ref.\,\cite{Jaries2025}), with the feature shifting to higher neutron numbers for lower $Z$. In the barium chain however no such flattening or bump is observed up to $N=95$. Instead, the slope becomes steeper, showing no indication of a kink as a result of an onset of deformation at $N=94$\mbox{--}$95$.

Two interpretations for the missing kink are possible. (i) If the systematic shift of the feature with decreasing $Z$ continues, the corresponding kink in barium could simply be located at $N\gtrsim96$ and thus outside the range covered here. (ii) Alternatively, the deformation may set in too gradually in the barium chain to produce a visible signature in the $\snn$ values at all. With $Z=56$, barium lies only six protons above the $Z=50$ shell closure, and the abruptness of the shape change that drives the effect in the heavier chains weakens as the proton number approaches the closed shell. In this case no kink would appear at any neutron number, and the $\snn$ curve would continue its smooth, steepening decrease.

Figure\,\ref{fig:s2n}(b) compares the experimental $\snn$ values with the predictions of a set of global mass models and energy-density functionals. The corresponding root-mean-square deviations are summarized in Table\,\ref{tab:models}. Over the six measured values ($N=90$\mbox{--}$95$), SV-min \cite{SVmin} reproduces the $\snn$ trend best with an rms deviation of 60\,keV, whereas SkM$^*$ \cite{SkM} deviates by more than 1\,MeV, with the remaining models lying in between. The picture changes when the absolute mass excesses are compared instead, as also listed in Table\,\ref{tab:models}. There WS4 \cite{WS4} is closest to the data with an rms deviation of 119\,keV, which is easily explained given that its parameters are fitted closely to the existing experimental masses of this region. It is followed by SkP \cite{SkP} and BSkG4 \cite{BSkG4}, whereas SV-min, which describes the $\snn$ trend best, is off by about 2\,MeV. The two rankings differ because they test different properties of a model. A deviation of the calculated mass surface that varies only slowly with $N$ shifts all absolute masses but largely cancels in $\snn$, whereas $\snn$ and its local slope probe the derivative of the mass surface and thus the underlying structural evolution. A model may accordingly reproduce masses well and trends poorly, or the converse.

A more demanding test is whether the models also reproduce the local slopes $\Delta\snn$, which are sensitive to the underlying structural evolution. Restricting the comparison to $N=93$\mbox{--}$95$, where all $\snn$ values derive solely from masses measured in this work, BSkG4 \cite{BSkG4} and SV-min perform best with rms deviations of 32 and 40\,keV, respectively, and the FRDM \cite{FRDM2012} worst with a deviation of 192\,keV. The characteristic experimental feature is the change of slope of $-64(17)$\,keV between $N=94$ and $N=95$ noted above. SV-min, UNEDF1, SkM$^*$ and WS4 predict a steepening slope, SkP, UNEDF0 and Duflo\,-\,Zuker yield an essentially constant or even flattening slope, and BSkG4, the FRDM and SLy4 overestimate the effect by a factor of two to four (Table\,\ref{tab:models}). No single model therefore reproduces both the absolute $\snn$ values and their local evolution, although the deviations found here remain small compared to the global rms uncertainties of 0.5 to 1.5\,MeV with which these models describe the nuclear chart as a whole. It should be noted that odd-$A$ nuclei are usually not calculated explicitly in EDF-based mass models but are estimated from the pairing gaps of the neighboring even-even nuclei \cite{Jaries2025}, which limits the significance of a slope comparison involving $N=93$ and $N=95$. Overall, SV-min and, to a lesser extent, BSkG4 provide the most balanced description in the measured range.

To decide between the missing kink scenarios (i) and (ii), we compare the quadrupole deformations and deformation energies predicted for barium with those of the chains in which a kink is observed. The predictions favor scenario (ii). Along the barium chain, BSkG4 \cite{BSkG4} predicts the quadrupole deformation to grow gradually, from $\beta_2 = 0.230$ at $N=90$ to $0.314$ at $N=95$, in steps of only $0.010$ to $0.020$ per neutron, whereas the chains in which a kink is observed exhibit abrupt increases at a single neutron number, from $\beta_2 = 0.229$ to $0.300$ at $N=90$ in Pr, from $0.250$ to $0.300$ at $N=91$ in Ce, and from $0.205$ to $0.235$ at $N=90$ and again from $0.280$ to $0.311$ at $N=94$ in La. The same distinction appears in the deformation energy of the WS4 model \cite{WS4}, which rises in constant steps of about $0.7$\,MeV per neutron along the barium chain, from $2.7$\,MeV at $N=90$ to $7.1$\,MeV at $N=96$, but by $0.9$ to $1.2$\,MeV per neutron at $N=91$\mbox{--}$92$ in Ce and Pr, from $3.1$ to $5.1$\,MeV and from $3.3$ to $5.5$\,MeV, respectively. These abrupt increases are indeed accompanied by a kink in the $\snn$ values of the same model. Evaluating $\snn$ from the BSkG4 mass table yields a local slope of $-19$\,keV at $N=91$ in Ce and of $+423$\,keV at $N=91$ in Pr, i.e.\ a pronounced flattening or even a bump, whereas the barium chain, for which no abrupt increase of $\beta_2$ is predicted, shows only a weak flattening of about $-115$\,keV at $N=93$\mbox{--}$94$ followed by a renewed steepening. A kink in $\snn$ thus requires a sudden gain of deformation energy, while a gradual shape change leaves $\snn$ smooth.

The positions of these features are, however, not quantitatively reproduced. The calculated deformations therefore only support the qualitative statement that a gradual shape change, as predicted for barium, does not produce a kink, but they cannot be used to predict at which neutron number a kink would appear in a given chain. The recently reported TITAN mass of $^{152}$Ba \cite{Yeh2026} also supports this hypothesis. Combined with our $^{150}$Ba value it yields $\snn(^{152}\mathrm{Ba}) = 7\,962(38)$\,keV and a slope of $-309(41)$\,keV at $N=96$, i.e.\ the decrease continues and, within the large uncertainty, may steepen further. No flattening is therefore observed up to $N=96$, which disfavors scenario (i) and supports scenario (ii). A more precise measurement of $^{152}$Ba and an extension to $^{153}$Ba would allow a firm conclusion.

In addition to the quadrupole deformation, octupole deformation has been predicted and observed in this region, with the barium isotopes around $N=88$\mbox{--}$90$ among the most pronounced cases in the nuclear chart \cite{Phillips1986}. Direct measurements of the $E3$ transition strength have established reflection-asymmetric shapes in $^{144}$Ba \cite{Bucher2016} and $^{146}$Ba \cite{Bucher2017}, and $^{146}$Ba is the only lanthanide predicted to be octupole-deformed by all nine energy-density functionals surveyed in Ref.\,\cite{Cao2020}. Towards higher neutron numbers the predictions diverge. The FRDM \cite{FRDM2012} and BSkG4 \cite{BSkG4} predict the octupole deformation to vanish abruptly between $N=91$ and $N=92$, from $|\beta_3| = 0.123$ and $0.125$, respectively, to exactly zero, whereas $\beta$-decay spectroscopy of $^{148,150}$Ba at ISOLDE, compared with symmetry-conserving configuration-mixing calculations, indicates increasingly quadrupole-deformed shapes that retain an octupole character up to $^{150}$Ba \cite{Lica2018}. The isotopes measured here thus span precisely the range in which the octupole collectivity of the barium chain is expected to weaken or disappear.

In the FRDM and BSkG4 the sudden loss of octupole correlation energy is directly visible in their own $\snn$ values. The FRDM predicts the local slope to change from $-590$\,keV at $N=92$ to $+110$\,keV at $N=93$, i.e.\ an increase of $\snn$. SLy4 and SkM$^*$ produce a plateau with slopes of about $+10$\,keV at $N=93$\mbox{--}$94$ and $N=91$\mbox{--}$92$, respectively, and BSkG4 shows a marked flattening at $N=93$\mbox{--}$94$. The measured slopes show no such feature but a smooth and monotonically increasing decline, which excludes an abrupt collapse of the octupole deformation at $N=92$\mbox{--}$93$ as predicted by these models. This does not imply the absence of the octupole degree of freedom, but rather that its evolution does not produce a resolvable feature in the two-neutron separation energies. An octupole contribution to the binding energy that is constant along the chain cancels in $\snn$, and one that varies linearly with $N$ cancels in the local slopes. Moreover, the associated gain in binding energy is small in this region. Ref.\,\cite{Cao2020} finds values below $500$\,keV for most reflection-asymmetric lanthanides, corresponding to potential-energy surfaces that are soft in the octupole direction and to an octupole collectivity of transitional rather than static character. A gain of this size affects the local slopes by only a fraction of its magnitude as long as it varies smoothly along the chain, and is then not resolvable against the observed slopes of $120$ to $340$\,keV. Only an abrupt disappearance, as predicted by the FRDM and BSkG4, would leave a comparable signature. The present data therefore constrain models in which the octupole deformation collapses at a single neutron number, but they cannot distinguish between a gradual weakening and the persisting octupole character suggested in Ref.\,\cite{Lica2018}. We note that the shape evolution discussed here is essentially axial. BSkG4, which includes triaxial degrees of freedom, predicts only weak triaxiality along the barium chain, with $\beta_{22} \leq 0.015$ over $N=90$\mbox{--}$96$, and the octupole-deformed lanthanides are found to be axially symmetric in Ref.\,\cite{Cao2020}, although a $\gamma$-soft character has been inferred for $^{146}$Ba from spectroscopy \cite{Mitchell2016}.

In summary, neither the quadrupole nor the octupole degree of freedom produces a resolvable feature in the $\snn$ values of barium up to $N=96$. The predicted deformations and the TITAN mass of $^{152}$Ba both indicate that the quadrupole deformation grows gradually in this chain, so that the kink observed in La, Ce and Pr is most likely absent in barium rather than shifted beyond the measured range. Models predicting an abrupt shape change along the barium chain, such as the octupole collapse in the FRDM and BSkG4, are disfavored by the data, while SV-min, which reproduces the steepening slope, describes the measured trend best.

Beyond the shape degrees of freedom, the new masses allow us to probe the neutron pairing correlations independently of the $\snn$ trend. The three-point indicator is evaluated here directly from the binding energies \cite{Hukkanen2023}:

\begin{equation}
\begin{aligned}
\Delta_n^{(3)}(Z,&N)
  =\frac{(-1)^{N+1}}{2}\\
    &
      \left(\mathrm{BE}(Z,N+1)-2\,\mathrm{BE}(Z,N)+\mathrm{BE}(Z,N-1)\right).
\end{aligned}
\end{equation}

From the masses of this work we obtain $981(4)$, $916(2)$, $976(2)$, $892(2)$, $1\,008(9)$ and $853(25)$\,keV for $N=90$\mbox{--}$95$, where the values at $N=90$ and $95$ additionally use the AME20 mass of $^{145}$Ba \cite{AME2020} and the TITAN mass of $^{152}$Ba \cite{Yeh2026}, respectively. The values alternate with the parity of $N$, the even-$N$ ones lying systematically about 100\,keV higher than their odd-$N$ neighbors. This staggering is expected and does not reflect a difference in the pairing correlations between even and odd $N$. At even $N$ the indicator contains a mean-field contribution from the single-particle level spacing in addition to the pairing gap \cite{Hukkanen2023}.

The odd-$N$ values, which probe the pairing gap of the unpaired neutron most directly, decrease slightly, by $63(25)$\,keV, between $N=91$ and $N=95$. The neutron pairing gap thus changes by only about 7\% across the measured range, and no anomaly of the kind reported for the rare-earth region at higher neutron numbers \cite{Vilen2018} is observed. The indicator discriminates the models independently of $\snn$. Over the odd-$N$ values BSkG4 and SV-min reproduce it best, with rms deviations of 17 and 36\,keV, whereas UNEDF1 and UNEDF0 underestimate the gap by about 180\,keV throughout and SkP overestimates it by a comparable amount.

At even $N$, the comparison therefore also tests this mean-field term. SV-min agrees best with the data, with an rms deviation of 27\,keV, and UNEDF1 remains the largest outlier with 193\,keV. More instructive than the absolute deviation is the amplitude of the staggering itself, i.e.\ the difference between the mean even-$N$ and odd-$N$ values, which isolates the mean-field term from the overall offset of a model. Experimentally it amounts to 101\,keV. It is present in all models considered here, but its size varies considerably. SV-min and UNEDF1 reproduce it to within about 10\,keV, even though UNEDF1 misses the absolute scale by almost 200\,keV, whereas the FRDM overestimates it by nearly a factor of two. A model may therefore describe the pairing gap well and the parity dependence poorly, or the converse. The ordering also differs from that obtained for $\snn$, which illustrates that $\Delta_n^{(3)}$ tests the pairing  strength rather than the global trend of the mass surface.

The models thus differ substantially not only in the absolute $\snn$ values but also in their local evolution, and these differences grow beyond the measured range. Since the $r$-process path in this region lies beyond the isotopes measured here, the spread in the predicted slopes translates directly into the uncertainty of the extrapolated neutron separation energies and thereby of the calculated abundances.

\subsection{Impact on the astrophysical $r$-process}

\begin{figure}[tbp]
\includegraphics[width=\linewidth]{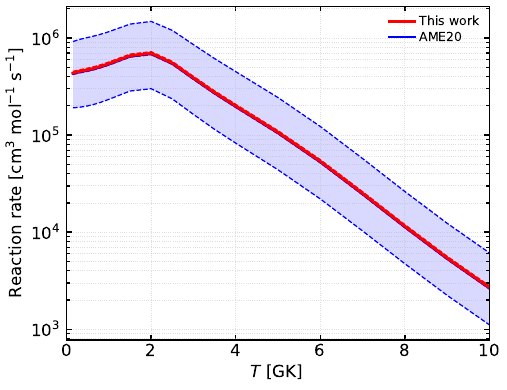}
\caption{\label{fig:rate}Astrophysical $^{150}$Ba$(n,\gamma)^{151}$Ba reaction rate calculated with TALYS \cite{Talys} using the AME20 masses (blue line and shaded band) and the masses of this work (red line and band). The lines show the calculations with the central mass values, the bands the mass-induced uncertainty obtained by shifting the mass excesses of $^{150}$Ba and $^{151}$Ba to the limits of their $1\,\sigma$ intervals. With the masses of this work, the uncertainty band shrinks to about $\pm4\%$ and is therefore barely wider than the line itself.}
\end{figure}

The neutron-capture $Q$ value of $^{150}$Ba, $Q_{n\gamma} = S_n(^{151}\mathrm{Ba}) = 3\,128(17)$\,keV, is now known with a precision of about 17\,keV, compared to the previous uncertainty of 400\,keV from the AME20 extrapolation, and is $6$\,keV larger than the value obtained with the AME20 masses of both nuclides ($3\,122$\,keV). To quantify the impact on the $^{150}$Ba$(n,\gamma)^{151}$Ba reaction rate, the rate was calculated with the TALYS code (version 2.2) \cite{Talys} using the set of nuclear models recommended for astrophysical applications in Ref.\,\cite{Rochman2025} (combination 85n8n1255). The mass-induced uncertainty of the rate was determined in a min-max approach, i.e.\ by repeating the calculation with the mass excesses shifted to the limits of their $1\,\sigma$ intervals. The resulting rates are shown in Fig.\,\ref{fig:rate}, where the lines correspond to the central mass values. With the AME20 input, the $1\,\sigma$ uncertainty band spans a factor of about 5 over the astrophysically relevant temperature range and is dominated entirely by the uncertainty of the extrapolated $^{151}$Ba mass. With the newly measured masses of this work, the band shrinks to about $\pm4\%$, consistent with the improvement of the $Q_{n\gamma}$ precision by a factor of 24. The ten most trusted model combinations of Ref.\,\cite{Rochman2025}, in contrast, yield rates between 0.4 and 1.25 times the recommended one at 0.5\,-\,3\,GK, so that the uncertainty of the rate is now dominated by the statistical-model inputs.

After freeze-out, the $A=151$ isobaric chain decays to the long-lived $^{151}$Eu via the 90-yr isotope $^{151}$Sm, while the neighboring $A=150$ chain terminates at $^{150}$Nd. Europium is one of the few heavy elements produced almost exclusively by the $r$-process and is therefore widely used as an observational tracer of $r$-process enrichment, e.g.\ via the $[\mathrm{Eu}/\mathrm{Fe}]$ ratio in metal-poor stars \cite{Palla2025}. The masses reported here determine the reaction flow through this region and thus enter the predicted final abundances at $A\approx150$\mbox{--}$151$. Mass sensitivity studies of Mumpower \textit{et al.}\ \cite{Mumpower2015,Mumpower2016}, in which individual masses were varied by $\pm0.5$\,MeV, quantify the resulting change of the final abundance pattern with a global metric $F$. The masses of $^{149-151}$Ba are listed among the influential ones, with $F$ values up to 1.22 for the four astrophysical trajectories considered there, namely low-entropy and high-entropy hot wind, cold wind and neutron-star merger \cite{Mumpower2016}. The masses of $^{146-148}$Ba were not varied in those studies because they were already experimentally known.

\begin{figure}[tbp]
\includegraphics[width=\linewidth]{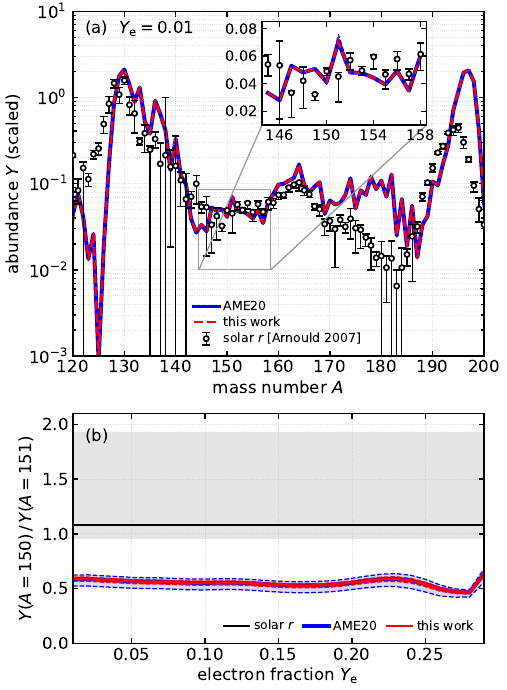}
\caption{\label{fig:abund}(a) Final $r$-process abundances for a parametrized trajectory with $Y_e=0.01$, calculated with the recommended TALYS model combination and the AME20 masses (blue) or the masses of this work (red), compared with the solar $r$-process abundances of Ref.\,\cite{Arnould2007} (open circles), which are normalized to $Y(\mathrm{Si})=10^6$. The calculated abundances were scaled by a single factor such that their sum over $145\leq A\leq160$ matches the solar one. The two calculations coincide on this scale. The inset shows the region around $A=150$ on a linear scale. (b) Abundance ratio $Y(A=150)/Y(A=151)$ as a function of the electron fraction $Y_e$ of the trajectory. The black line and the gray band show the solar ratio and its range \cite{Arnould2007}.}
\end{figure}

To explore the impact of the more precise mass values on the final $r$-process abundances, reaction network calculations were performed with the WinNet code (version 1.1.6) \cite{Reichert2023} for parametrized trajectories with constant electron fractions $Y_e$ from 0.01 to 0.29 in steps of 0.01, the range in which the reaction flow reaches the rare-earth region. The trajectories follow the adiabatic-expansion model of Ref.\,\cite{Freiburghaus1999}, which was developed for core-collapse supernovae, with a modified expansion timescale. Temperature and density evolve as $T=9\,\mathrm{GK}\,(1+t/\tau)^{-1}$ and $\rho=6.1\times10^{6}\,\mathrm{g\,cm^{-3}}\,(1+t/\tau)^{-3}$ with $\tau=12$\,ms, corresponding to a homologous expansion from a radius of 100\,km with a velocity of about 8300\,km\,s$^{-1}$. The calculations start in nuclear statistical equilibrium at an entropy of 52\,$k_B$ per baryon and include nuclear self-heating. Test calculations with slightly different initial conditions changed the results only marginally. All reaction rates, including $\beta$ decays and $\beta$-delayed neutron emission, were taken from the JINA REACLIB database \cite{Cyburt2010}, and fission was treated with the default settings of WinNet \cite{Reichert2023}. The $^{150}$Ba$(n,\gamma)^{151}$Ba and $^{151}$Ba$(n,\gamma)^{152}$Ba rates were replaced by TALYS rates calculated with the recommended model combination, fitted in the REACLIB format, and the inverse $(\gamma,n)$ rates were derived from detailed balance. For $Y_e=0.01$, the calculations were repeated with all ten most trusted model combinations of Ref.\,\cite{Rochman2025}. As for the rate, three calculations were performed for each mass set, one with the central masses of $^{150}$Ba and $^{151}$Ba and two with both masses shifted in opposite directions by $1\,\sigma$. 
The calculated final abundances were scaled such that their sum over $145\leq A\leq160$ matches that of the solar $r$-process abundances of Ref.\,\cite{Arnould2007}.

The new masses leave the calculated abundances essentially unchanged but narrow their mass-induced uncertainty (Fig.\,\ref{fig:abund}). Figure\,\ref{fig:abund}(a) shows this for $Y_e=0.01$, which lies at the extreme neutron-rich end of the conditions discussed for $r$-process sites. Such conditions correspond to the main $r$ process, which dominates the abundances between $A\approx120$ and 200, and this trajectory was chosen because the resulting pattern resembles the solar one most closely in this region. In the rare-earth region, $A\approx145$\mbox{--}$165$, the calculated pattern follows the solar one to within a factor of two, whereas the abundances at $A\approx170$\mbox{--}$185$ and in the third peak are overestimated. The conclusions drawn here, however, hold for all trajectories (see Fig.\,\ref{fig:abund}(b)). For all of them, the abundances obtained with the central AME20 masses and with those of this work differ by less than $0.2\%$, while the mass-induced variation of $Y(A=150)$ decreases from up to $6\%$ to below $0.6\%$. For $Y_e>0.29$ the abundances at $A\gtrsim140$ drop by many orders of magnitude and are not shown.

Independently of the masses, the calculated ratio $Y(A=150)/Y(A=151)$ stays about a factor of two below the solar value of $1.08^{+0.85}_{-0.13}$ \cite{Arnould2007} for all $Y_e$ (Fig.\,\ref{fig:abund}(b)). At $Y_e=0.01$, it amounts to 0.59, mainly due to an overproduction of $A=151$ by about 50\%, while $A=150$ is reproduced to within 20\%. The discrepancy is far larger than the remaining mass-induced uncertainty. Since any combination of these trajectories yields a weighted average of their individual ratios, which lie between 0.46 and 0.63, it cannot be removed by combining trajectories with different electron fractions either, independent of their relative weights. Nor is it removed by the alternative TALYS model combinations, which, for $Y_e=0.01$, change the $^{150}$Ba$(n,\gamma)^{151}$Ba rate by up to a factor of 2.4 but $Y(A=150)$ and $Y(A=151)$ by less than 10\%. The same odd-even pattern, with odd mass numbers overproduced relative to their even neighbors, appears throughout $A\approx145$\mbox{--}$152$ (inset of Fig.\,\ref{fig:abund}(a)). The discrepancy therefore does not originate from the barium masses or the capture rates studied here. It may reflect the simplified parametrized trajectories, which do not represent a realistic $r$-process environment, as well as other nuclear inputs of the network, e.g.\ the $\beta$-decay properties of the very neutron-rich nuclei along the isobaric chains.

In summary, the new masses do not shift the calculated rate and abundances significantly, but they reduce the mass-related uncertainty to a level that is small compared to that of the statistical-model inputs. For the masses beyond $N=95$, the measured $\snn$ values and their steepening slope provide a benchmark that favors SV-min and BSkG4 (Sec.\,\ref{sec:s2n}).

\section{Summary}
\label{sec:summary}

The masses of the neutron-rich isotopes $^{146-151}$Ba were measured with the JYFLTRAP double Penning trap employing the PI-ICR technique against isobaric reference ions, including the first Penning-trap mass measurement of $^{151}$Ba. The new mass values reach uncertainties of $1.3$\mbox{--}$16$\,keV. They resolve an inconsistent literature entry for $^{146}$Ba, for which the AME20 value is found to be too high by about $20$\,keV, improve the precision for $^{147}$Ba by a factor of 15, reveal a significant deviation from AME20 of $+9.1(21)$\,keV for $^{148}$Ba, confirm the CPT-based values for $^{149,150}$Ba, and expose large systematic deviations of the FRS-ESR storage-ring results for $^{149,150}$Ba. The mass of $^{151}$Ba was found to agree with the AME20 extrapolation within $14$\,keV, with a 25-fold improved precision, and with a recent independent time-of-flight measurement \cite{Yeh2026} within $1.0\,\sigma$.

The two-neutron separation energies of the barium chain are now established up to $N=95$ and show a significantly steepening decrease, with no indication of the flattening or kink that marks the onset of quadrupole deformation in the heavier isotopic chains. Among the models considered, SV-min reproduces the $\snn$ values and slopes best, while no single model reproduces both the absolute masses and their trend best. The data further exclude the abrupt collapse of the octupole deformation around $N=92$ predicted by the FRDM and BSkG4. We therefore conclude that neither the gradual growth of the quadrupole deformation nor the predicted and observed octupole collectivity of the neutron-rich barium isotopes leaves a resolvable imprint on the two-neutron separation energies. The three-point indicator $\Delta_n^{(3)}$ derived from the new masses yields a neutron pairing gap that decreases by only $63(25)$\,keV, i.e.\ about 7\%, over $N=91$\mbox{--}$95$, showing no sign of the pairing anomaly reported for the rare-earth region at higher neutron numbers \cite{Vilen2018}.

The precisely determined $Q_{n\gamma}$ value of $^{150}$Ba removes the dominant mass-related uncertainty of the $^{150}$Ba$(n,\gamma)^{151}$Ba reaction rate and thereby sharpens the nuclear-physics input for modeling the $r$-process abundances in the region of the rare-earth peak, in particular for the $A=151$ chain feeding long-lived $^{151}$Eu. Network calculations show that the new masses change the final abundances at $A=150$\mbox{--}$151$ by less than $0.2\%$ but reduce the mass-induced uncertainty of $Y(A=150)$ from up to $6\%$ to below $0.6\%$.

\begin{acknowledgments}
We acknowledge the staff of the Accelerator Laboratory of University of Jyväskylä (JYFL-ACCLAB) for providing stable online beam. We thank the support by the Research Council of Finland projects under grant numbers No. 354968, 374065 (Centre of Excellence in Neutron-Star Physics), 354589, 368322, and 369714.
\end{acknowledgments}

\section*{Data availability}
The datasets generated in the experiment and analyzed for the current study are publicly available at \cite{Opendata}.

\bibliography{mybib}

@article{Arcones2023,
  title = {{Origin of the elements}},
  author = {Arcones, Almudena and Thielemann, Friedrich-Karl},
  journal = {Astron. Astrophys. Rev.},
  volume = {31},
  number = {1},
  pages = {1},
  year = {2023},
  month = {12},
  publisher = {Springer},
  doi = {10.1007/s00159-022-00146-x},
  url = {https://doi.org/10.1007/s00159-022-00146-x}
}

@article{Cowan2021,
  title = {{Origin of the heaviest elements: The rapid neutron-capture process}},
  author = {Cowan, John J. and Sneden, Christopher and Lawler, James E. and Aprahamian, Ani and Wiescher, Michael and Langanke, Karlheinz and Mart{\'i}nez-Pinedo, Gabriel and Thielemann, Friedrich-Karl},
  journal = {Rev. Mod. Phys.},
  volume = {93},
  issue = {1},
  pages = {015002},
  year = {2021},
  month = {2},
  publisher = {American Physical Society},
  doi = {10.1103/RevModPhys.93.015002},
  url = {https://link.aps.org/doi/10.1103/RevModPhys.93.015002}
}

@article{Mumpower2016,
  title = {{The impact of individual nuclear properties on r-process nucleosynthesis}},
  author = {Mumpower, M. R. and Surman, R. and McLaughlin, G. C. and Aprahamian, A.},
  journal = {Prog. Part. Nucl. Phys.},
  volume = {86},
  pages = {86--126},
  year = {2016},
  month = {1},
  publisher = {Elsevier},
  doi = {10.1016/j.ppnp.2015.09.001},
  url = {https://doi.org/10.1016/j.ppnp.2015.09.001}
}

@article{NUBASE2020,
  title = {{The NUBASE2020 evaluation of nuclear physics properties}},
  author = {Kondev, F. G. and Wang, M. and Huang, W. J. and Naimi, S. and Audi, G.},
  journal = {Chin. Phys. C},
  volume = {45},
  number = {3},
  pages = {030001},
  year = {2021},
  month = {3},
  publisher = {IOP Publishing},
  doi = {10.1088/1674-1137/abddae},
  url = {https://doi.org/10.1088/1674-1137/abddae}
}

@article{Mumpower2015JPG,
  title = {{The impact of uncertain nuclear masses near closed shells on the r-process abundance pattern}},
  author = {Mumpower, M. and Surman, R. and Fang, D.-L. and Beard, M. and Aprahamian, A.},
  journal = {J. Phys. G},
  volume = {42},
  number = {3},
  pages = {034027},
  year = {2015},
  month = {2},
  publisher = {IOP Publishing},
  doi = {10.1088/0954-3899/42/3/034027},
  url = {https://doi.org/10.1088/0954-3899/42/3/034027},
}

@article{Mumpower2015,
  title = {{Impact of individual nuclear masses on r-process abundances}},
  author = {Mumpower, M. R. and Surman, R. and Fang, D.-L. and Beard, M. and M{\"o}ller, P. and Kawano, T. and Aprahamian, A.},
  journal = {Phys. Rev. C},
  volume = {92},
  issue = {3},
  pages = {035807},
  year = {2015},
  month = {9},
  publisher = {American Physical Society},
  doi = {10.1103/PhysRevC.92.035807},
  url = {https://link.aps.org/doi/10.1103/PhysRevC.92.035807}
}

@article{Mumpower2012,
  title = {{Formation of the rare-earth peak: Gaining insight into late-time r-process dynamics}},
  author = {Mumpower, M. R. and McLaughlin, G. C. and Surman, R.},
  journal = {Phys. Rev. C},
  volume = {85},
  issue = {4},
  pages = {045801},
  year = {2012},
  month = {4},
  publisher = {American Physical Society},
  doi = {10.1103/PhysRevC.85.045801},
  url = {https://link.aps.org/doi/10.1103/PhysRevC.85.045801}
}

@article{Surman1997,
  title = {{Source of the rare-earth element peak in r-process nucleosynthesis}},
  author = {Surman, R. and Engel, J. and Bennett, J. R. and Meyer, B. S.},
  journal = {Phys. Rev. Lett.},
  volume = {79},
  issue = {10},
  pages = {1809--1812},
  year = {1997},
  month = {9},
  publisher = {American Physical Society},
  doi = {10.1103/PhysRevLett.79.1809},
  url = {https://link.aps.org/doi/10.1103/PhysRevLett.79.1809}
}

@article{Palla2025,
  title = {{Europium, we have a problem. Modelling r-process enrichment across Local Group galaxies}},
  author = {Palla, M. and Molero, M. and Romano, D. and Mucciarelli, A.},
  journal = {Astron. Astrophys.},
  volume = {699},
  pages = {A209},
  year = {2025},
  month = {7},
  publisher = {EDP Sciences},
  doi = {10.1051/0004-6361/202554535},
  url = {https://doi.org/10.1051/0004-6361/202554535}
}

@article{Jaries2024,
  title = {{Probing the N = 104 midshell region for the r process via precision mass spectrometry of neutron-rich rare-earth isotopes with the JYFLTRAP double Penning trap}},
  author = {Jaries, A. and Nikas, S. and Kankainen, A. and Eronen, T. and Beliuskina, O. and Dickel, T. and Flayol, M. and Ge, Z. and Hukkanen, M. and Mougeot, M. and Pohjalainen, I. and Raggio, A. and Reponen, M. and Ruotsalainen, J. and Stryjczyk, M. and Virtanen, V.},
  journal = {Phys. Rev. C},
  volume = {110},
  issue = {4},
  pages = {045809},
  year = {2024},
  month = {10},
  publisher = {American Physical Society},
  doi = {10.1103/PhysRevC.110.045809},
  url = {https://link.aps.org/doi/10.1103/PhysRevC.110.045809}
}

@article{Savard2006,
  title = {{Studies of neutron-rich isotopes with the CPT mass spectrometer and the CARIBU project}},
  author = {Savard, G. and Wang, J. C. and Sharma, K. S. and Sharma, H. and Clark, J. A. and Boudreau, C. and Buchinger, F. and Crawford, J. E. and Greene, J. P. and Gulick, S. and Hecht, A. A. and Lee, J. K. P. and Levand, A. F. and Scielzo, N. D. and Trimble, W. and Vaz, J. and Zabransky, B. J.},
  journal = {Int. J. Mass Spectrom.},
  volume = {251},
  number = {2--3},
  pages = {252--259},
  year = {2006},
  month = {4},
  publisher = {Elsevier},
  doi = {10.1016/j.ijms.2006.01.047},
  url = {https://doi.org/10.1016/j.ijms.2006.01.047}
}

@phdthesis{Orford2018thesis,
  title = {{A phase-imaging technique for precision mass measurements of neutron-rich nuclei with the Canadian Penning Trap mass spectrometer}},
  author = {Orford, Rodney},
  school = {McGill University},
  address = {Montreal, Canada},
  year = {2018},
  todo = {add permanent URL (escholarship.mcgill.ca)}
}

@phdthesis{Knoebel2008,
  title = {{Neuartige isochrone Massenmessung kurzlebiger neutronenreicher, gespeicherter Kerne am FRS-ESR}},
  author = {Kn{\"o}bel, Ronja},
  school = {Justus-Liebig-Universit{\"a}t Gie{\ss}en},
  address = {Gie{\ss}en, Germany},
  year = {2008},
  todo = {verify institution and add URL}
}

@article{Sun2008,
  title = {{Nuclear structure studies of short-lived neutron-rich nuclei with the novel large-scale isochronous mass spectrometry at the FRS-ESR facility}},
  author = {Sun, B. and Kn{\"o}bel, R. and Litvinov, Yu. A. and Geissel, H. and Meng, J. and Beckert, K. and Bosch, F. and Boutin, D. and Brandau, C. and Chen, L. and Cullen, I. J. and Dimopoulou, C. and Fabian, B. and Hausmann, M. and Kozhuharov, C. and Litvinov, S. A. and Mazzocco, M. and Montes, F. and M{\"u}nzenberg, G. and Musumarra, A. and Nakajima, S. and Nociforo, C. and Nolden, F. and Ohtsubo, T. and Ozawa, A. and Patyk, Z. and Pla{\ss}, W. R. and Scheidenberger, C. and Steck, M. and Suzuki, T. and Walker, P. M. and Weick, H. and Winckler, N. and Winkler, M. and Yamaguchi, T.},
  journal = {Nucl. Phys. A},
  volume = {812},
  number = {1--4},
  pages = {1--12},
  year = {2008},
  month = {11},
  publisher = {Elsevier},
  doi = {10.1016/j.nuclphysa.2008.08.013},
  url = {https://doi.org/10.1016/j.nuclphysa.2008.08.013}
}

@article{Karvonen2008,
  title = {{A sextupole ion beam guide to improve the efficiency and beam quality at IGISOL}},
  author = {Karvonen, P. and Moore, I. D. and Sonoda, T. and Kessler, T. and Penttil{\"a}, H. and Per{\"a}j{\"a}rvi, K. and Ronkanen, P. and {\"A}yst{\"o}, J.},
  journal = {Nucl. Instrum. Methods Phys. Res. B},
  volume = {266},
  number = {21},
  pages = {4794--4807},
  year = {2008},
  month = {11},
  publisher = {Elsevier},
  doi = {10.1016/j.nimb.2008.07.022},
  url = {https://doi.org/10.1016/j.nimb.2008.07.022}
}

@article{Nieminen2001,
  title = {{Beam cooler for low-energy radioactive ions}},
  author = {Nieminen, A. and Huikari, J. and Jokinen, A. and {\"A}yst{\"o}, J. and Campbell, P. and Cochrane, E. C. A.},
  journal = {Nucl. Instrum. Methods Phys. Res. A},
  volume = {469},
  number = {2},
  pages = {244--253},
  year = {2001},
  month = {8},
  publisher = {Elsevier},
  doi = {10.1016/S0168-9002(00)00750-6},
  url = {https://doi.org/10.1016/S0168-9002(00)00750-6}
}

@article{Savard1991,
  title = {{A new cooling technique for heavy ions in a Penning trap}},
  author = {Savard, G. and Becker, St. and Bollen, G. and Kluge, H.-J. and Moore, R. B. and Otto, Th. and Schweikhard, L. and Stolzenberg, H. and Wiess, U.},
  journal = {Phys. Lett. A},
  volume = {158},
  number = {5},
  pages = {247--252},
  year = {1991},
  month = {9},
  publisher = {Elsevier},
  doi = {10.1016/0375-9601(91)91008-2},
  url = {https://doi.org/10.1016/0375-9601(91)91008-2}
}

@article{Eliseev2013,
  title = {{Phase-imaging ion-cyclotron-resonance measurements for short-lived nuclides}},
  author = {Eliseev, S. and Blaum, K. and Block, M. and Droese, C. and Goncharov, M. and Minaya Ramirez, E. and Nesterenko, D. A. and Novikov, Yu. N. and Schweikhard, L.},
  journal = {Phys. Rev. Lett.},
  volume = {110},
  issue = {8},
  pages = {082501},
  year = {2013},
  month = {2},
  publisher = {American Physical Society},
  doi = {10.1103/PhysRevLett.110.082501},
  url = {https://link.aps.org/doi/10.1103/PhysRevLett.110.082501}
}

@article{Nesterenko2018,
  title = {{Phase-Imaging Ion-Cyclotron-Resonance technique at the JYFLTRAP double Penning trap mass spectrometer}},
  author = {Nesterenko, D. A. and Eronen, T. and Kankainen, A. and Canete, L. and Jokinen, A. and Moore, I. D. and Penttil{\"a}, H. and Rinta-Antila, S. and de Roubin, A. and Vil{\'e}n, M.},
  journal = {Eur. Phys. J. A},
  volume = {54},
  number = {9},
  pages = {154},
  year = {2018},
  month = {9},
  publisher = {Springer},
  doi = {10.1140/epja/i2018-12589-y},
  url = {https://doi.org/10.1140/epja/i2018-12589-y}
}

@article{Nesterenko2021,
  title = {{Study of radial motion phase advance during motion excitations in a Penning trap and accuracy of JYFLTRAP mass spectrometer}},
  author = {Nesterenko, D. A. and Eronen, T. and Ge, Z. and Kankainen, A. and Vil{\'e}n, M.},
  journal = {Eur. Phys. J. A},
  volume = {57},
  number = {11},
  pages = {302},
  year = {2021},
  month = {11},
  publisher = {Springer},
  doi = {10.1140/epja/s10050-021-00608-3},
  url = {https://doi.org/10.1140/epja/s10050-021-00608-3}
}

@article{Kellerbauer2003,
  title = {{From direct to absolute mass measurements: A study of the accuracy of ISOLTRAP}},
  author = {Kellerbauer, A. and Blaum, K. and Bollen, G. and Herfurth, F. and Kluge, H.-J. and Kuckein, M. and Sauvan, E. and Scheidenberger, C. and Schweikhard, L.},
  journal = {Eur. Phys. J. D},
  volume = {22},
  number = {1},
  pages = {53--64},
  year = {2003},
  month = {1},
  publisher = {Springer},
  doi = {10.1140/epjd/e2002-00222-0},
  url = {https://doi.org/10.1140/epjd/e2002-00222-0}
}

@article{Birge1932,
  title = {{The calculation of errors by the method of least squares}},
  author = {Birge, Raymond T.},
  journal = {Phys. Rev.},
  volume = {40},
  issue = {2},
  pages = {207--227},
  year = {1932},
  month = {4},
  publisher = {American Physical Society},
  doi = {10.1103/PhysRev.40.207},
  url = {https://link.aps.org/doi/10.1103/PhysRev.40.207}
}

@article{AME2020,
  title = {{The AME 2020 atomic mass evaluation (I). Evaluation of input data, and adjustment procedures}},
  author = {Huang, W. J. and Wang, Meng and Kondev, F. G. and Audi, G. and Naimi, S.},
  journal = {Chin. Phys. C},
  volume = {45},
  number = {3},
  pages = {030002},
  year = {2021},
  month = {3},
  publisher = {IOP Publishing},
  doi = {10.1088/1674-1137/abddb0},
  url = {https://doi.org/10.1088/1674-1137/abddb0}
}

@article{AME2020II,
  title = {{The AME 2020 atomic mass evaluation (II). Tables, graphs and references}},
  author = {Wang, Meng and Huang, W. J. and Kondev, F. G. and Audi, G. and Naimi, S.},
  journal = {Chin. Phys. C},
  volume = {45},
  number = {3},
  pages = {030003},
  year = {2021},
  month = {3},
  publisher = {IOP Publishing},
  doi = {10.1088/1674-1137/abddaf},
  url = {https://doi.org/10.1088/1674-1137/abddaf},
  todo = {verify DOI}
}

@misc{NNDC,
  title = {{NuDat database, National Nuclear Data Center}},
  author = {{Brookhaven National Laboratory}},
  howpublished = {\url{https://www.nndc.bnl.gov/nudat3/}},
  year = {2025},
  note = {Retrieved 28.08.2026}
}

@article{Lica2018,
  title = {{Evolution of deformation in neutron-rich Ba isotopes up to A = 150}},
  author = {Lic{\u a}, R. and Benzoni, G. and Rodr{\'i}guez, T. R. and Borge, M. J. G. and Fraile, L. M. and Mach, H. and Morales, A. I. and Madurga, M. and Sotty, C. O. and Vedia, V. and De Witte, H. and Benito, J. and Bernard, R. N. and Berry, T. and Bracco, A. and Camera, F. and Ceruti, S. and Charviakova, V. and Cieplicka-Ory{\'n}czak, N. and Costache, C. and Crespi, F. C. L. and Creswell, J. and Fernandez-Mart{\'i}nez, G. and Fynbo, H. and Greenlees, P. T. and Homm, I. and Huyse, M. and Jolie, J. and Karayonchev, V. and K{\"o}ster, U. and Konki, J. and Kr{\"o}ll, T. and Kurcewicz, J. and Kurtukian-Nieto, T. and Lazarus, I. and Lund, M. V. and M{\u a}rginean, N. and M{\u a}rginean, R. and Mihai, C. and Mihai, R. E. and Negret, A. and Orduz, A. and Patyk, Z. and Pascu, S. and Pucknell, V. and Rahkila, P. and Rapisarda, E. and Regis, J. M. and Robledo, L. M. and Rotaru, F. and Saed-Samii, N. and S{\'a}nchez-Tembleque, V. and Stanoiu, M. and Tengblad, O. and Thuerauf, M. and Turturica, A. and Van Duppen, P. and Warr, N.},
  collaboration = {IDS Collaboration},
  journal = {Phys. Rev. C},
  volume = {97},
  issue = {2},
  pages = {024305},
  year = {2018},
  month = {2},
  publisher = {American Physical Society},
  doi = {10.1103/PhysRevC.97.024305},
  url = {https://link.aps.org/doi/10.1103/PhysRevC.97.024305}
}

@article{Mitchell2016,
  title = {{$\gamma$-soft $^{146}$Ba and the role of non-axial shapes at $N\sim90$}},
  author = {Mitchell, A. J. and Lister, C. J. and McCutchan, E. A. and Albers, M. and Ayangeakaa, A. D. and Bertone, P. F. and Carpenter, M. P. and Chiara, C. J. and Chowdhury, P. and Clark, J. A. and Copp, P. and David, H. M. and Deo, A. Y. and DiGiovine, B. and D'Olympia, N. and Dungan, R. and Harding, R. D. and Harker, J. and Hota, S. S. and Janssens, R. V. F. and Kondev, F. G. and Liu, S. H. and Ramayya, A. V. and Rissanen, J. and Savard, G. and Seweryniak, D. and Shearman, R. and Sonzogni, A. A. and Tabor, S. L. and Walters, W. B. and Wang, E. and Zhu, S.},
  journal = {Phys. Rev. C},
  volume = {93},
  issue = {1},
  pages = {014306},
  year = {2016},
  month = {1},
  publisher = {American Physical Society},
  doi = {10.1103/PhysRevC.93.014306},
  url = {https://link.aps.org/doi/10.1103/PhysRevC.93.014306}
}

@article{Bucher2017,
  title = {{Direct Evidence for Octupole Deformation in $^{146}$Ba and the Origin of Large $E1$ Moment Variations in Reflection-Asymmetric Nuclei}},
  author = {Bucher, B. and Zhu, S. and Wu, C. Y. and Janssens, R. V. F. and Bernard, R. N. and Robledo, L. M. and Rodr{\'i}guez, T. R. and Cline, D. and Hayes, A. B. and Ayangeakaa, A. D. and Buckner, M. Q. and Campbell, C. M. and Carpenter, M. P. and Clark, J. A. and Crawford, H. L. and David, H. M. and Dickerson, C. and Harker, J. and Hoffman, C. R. and Kay, B. P. and Kondev, F. G. and Lauritsen, T. and Macchiavelli, A. O. and Pardo, R. C. and Savard, G. and Seweryniak, D. and Vondrasek, R.},
  journal = {Phys. Rev. Lett.},
  volume = {118},
  issue = {15},
  pages = {152504},
  year = {2017},
  month = {4},
  publisher = {American Physical Society},
  doi = {10.1103/PhysRevLett.118.152504},
  url = {https://link.aps.org/doi/10.1103/PhysRevLett.118.152504}
}

@article{Phillips1986,
  title = {{Octupole deformation in neutron-rich barium isotopes}},
  author = {Phillips, W. R. and Ahmad, I. and Emling, H. and Holzmann, R. and Janssens, R. V. F. and Khoo, T.-L. and Drigert, M. W.},
  journal = {Phys. Rev. Lett.},
  volume = {57},
  issue = {26},
  pages = {3257--3260},
  year = {1986},
  month = {12},
  publisher = {American Physical Society},
  doi = {10.1103/PhysRevLett.57.3257},
  url = {https://link.aps.org/doi/10.1103/PhysRevLett.57.3257}
}

@article{Cao2020,
  title = {{Landscape of pear-shaped even-even nuclei}},
  author = {Cao, Y. and Agbemava, S. E. and Afanasjev, A. V. and Nazarewicz, W. and Olsen, E.},
  journal = {Phys. Rev. C},
  volume = {102},
  issue = {2},
  pages = {024311},
  year = {2020},
  month = {8},
  publisher = {American Physical Society},
  doi = {10.1103/PhysRevC.102.024311},
  url = {https://link.aps.org/doi/10.1103/PhysRevC.102.024311}
}

@article{SkM,
  title = {{Towards a better parametrisation of Skyrme-like effective forces: A critical study of the SkM force}},
  author = {Bartel, J. and Quentin, P. and Brack, M. and Guet, C. and H{\aa}kansson, H.-B.},
  journal = {Nucl. Phys. A},
  volume = {386},
  number = {1},
  pages = {79--100},
  year = {1982},
  month = {8},
  publisher = {Elsevier},
  doi = {10.1016/0375-9474(82)90403-1},
  url = {https://doi.org/10.1016/0375-9474(82)90403-1}
}

@article{SkP,
  title = {{Hartree-Fock-Bogolyubov description of nuclei near the neutron-drip line}},
  author = {Dobaczewski, J. and Flocard, H. and Treiner, J.},
  journal = {Nucl. Phys. A},
  volume = {422},
  number = {1},
  pages = {103--139},
  year = {1984},
  month = {6},
  publisher = {Elsevier},
  doi = {10.1016/0375-9474(84)90433-0},
  url = {https://doi.org/10.1016/0375-9474(84)90433-0}
}

@article{SVmin,
  title = {{Variations on a theme by Skyrme: A systematic study of adjustments of model parameters}},
  author = {Kl{\"u}pfel, P. and Reinhard, P.-G. and B{\"u}rvenich, T. J. and Maruhn, J. A.},
  journal = {Phys. Rev. C},
  volume = {79},
  issue = {3},
  pages = {034310},
  year = {2009},
  month = {3},
  publisher = {American Physical Society},
  doi = {10.1103/PhysRevC.79.034310},
  url = {https://link.aps.org/doi/10.1103/PhysRevC.79.034310}
}

@article{UNEDF0,
  title = {{Nuclear energy density optimization}},
  author = {Kortelainen, M. and Lesinski, T. and Mor{\'e}, J. and Nazarewicz, W. and Sarich, J. and Schunck, N. and Stoitsov, M. V. and Wild, S.},
  journal = {Phys. Rev. C},
  volume = {82},
  issue = {2},
  pages = {024313},
  year = {2010},
  month = {8},
  publisher = {American Physical Society},
  doi = {10.1103/PhysRevC.82.024313},
  url = {https://link.aps.org/doi/10.1103/PhysRevC.82.024313}
}

@article{UNEDF1,
  title = {{Nuclear energy density optimization: Large deformations}},
  author = {Kortelainen, M. and McDonnell, J. and Nazarewicz, W. and Reinhard, P.-G. and Sarich, J. and Schunck, N. and Stoitsov, M. V. and Wild, S. M.},
  journal = {Phys. Rev. C},
  volume = {85},
  issue = {2},
  pages = {024304},
  year = {2012},
  month = {2},
  publisher = {American Physical Society},
  doi = {10.1103/PhysRevC.85.024304},
  url = {https://link.aps.org/doi/10.1103/PhysRevC.85.024304}
}

@article{SLy4,
  title = {{A Skyrme parametrization from subnuclear to neutron star densities Part II. Nuclei far from stabilities}},
  author = {Chabanat, E. and Bonche, P. and Haensel, P. and Meyer, J. and Schaeffer, R.},
  journal = {Nucl. Phys. A},
  volume = {635},
  number = {1--2},
  pages = {231--256},
  year = {1998},
  month = {5},
  publisher = {Elsevier},
  doi = {10.1016/S0375-9474(98)00180-8},
  url = {https://doi.org/10.1016/S0375-9474(98)00180-8}
}

@article{FRDM2012,
  title = {{Nuclear ground-state masses and deformations: FRDM(2012)}},
  author = {M{\"o}ller, P. and Sierk, A. J. and Ichikawa, T. and Sagawa, H.},
  journal = {At. Data Nucl. Data Tables},
  volume = {109--110},
  pages = {1--204},
  year = {2016},
  month = {5},
  publisher = {Elsevier},
  doi = {10.1016/j.adt.2015.10.002},
  url = {https://doi.org/10.1016/j.adt.2015.10.002}
}

@article{BSkG4,
  title = {{Skyrme-Hartree-Fock-Bogoliubov mass models on a 3D mesh: IV. Improved description of the isospin dependence of pairing}},
  author = {Grams, G. and Shchechilin, N. N. and S{\'a}nchez-Fern{\'a}ndez, A. and Ryssens, W. and Chamel, N. and Goriely, S.},
  journal = {Eur. Phys. J. A},
  volume = {61},
  number = {2},
  pages = {35},
  year = {2025},
  month = {2},
  publisher = {Springer},
  doi = {10.1140/epja/s10050-025-01503-x},
  url = {https://doi.org/10.1140/epja/s10050-025-01503-x}
}

@article{DufloZuker,
  title = {{Microscopic mass formulas}},
  author = {Duflo, J. and Zuker, A. P.},
  journal = {Phys. Rev. C},
  volume = {52},
  issue = {1},
  pages = {R23--R27},
  year = {1995},
  month = {7},
  publisher = {American Physical Society},
  doi = {10.1103/PhysRevC.52.R23},
  url = {https://link.aps.org/doi/10.1103/PhysRevC.52.R23}
}

@article{WS4,
  title = {{Surface diffuseness correction in global mass formula}},
  author = {Wang, Ning and Liu, Min and Wu, Xizhen and Meng, Jie},
  journal = {Phys. Lett. B},
  volume = {734},
  pages = {215--219},
  year = {2014},
  month = {6},
  publisher = {Elsevier},
  doi = {10.1016/j.physletb.2014.05.049},
  url = {https://doi.org/10.1016/j.physletb.2014.05.049}
}

@article{Talys,
  title = {{TALYS: modeling of nuclear reactions}},
  author = {Koning, Arjan and Hilaire, Stephane and Goriely, Stephane},
  journal = {Eur. Phys. J. A},
  volume = {59},
  number = {6},
  pages = {131},
  year = {2023},
  month = {6},
  publisher = {Springer},
  doi = {10.1140/epja/s10050-023-01034-3},
  url = {https://doi.org/10.1140/epja/s10050-023-01034-3}
}

@inproceedings{K130,
  title = {{New K130 cyclotron at Jyv\"askyl\"a}},
  author = {Liukkonen, E.},
  booktitle = {Proceedings of the 13th International Conference on Cyclotrons and their Applications},
  address = {Vancouver, BC, Canada},
  pages = {22--27},
  year = {1992},
  publisher = {World Scientific},
  url = {https://proceedings.jacow.org/c92/papers/i-03.pdf}
}

@article{Ray2025,
  title = {{Phase-imaging ion-cyclotron-resonance mass spectrometry with the Canadian Penning Trap at CARIBU}},
  author = {Ray, D. and Valverde, A. A. and Brodeur, M. and Buchinger, F. and Clark, J. A. and Liu, B. and Morgan, G. E. and Orford, R. and Porter, W. S. and Savard, G. and Sharma, K. S. and Yan, X. L.},
  journal = {Nucl. Instrum. Methods Phys. Res. A},
  volume = {1076},
  pages = {170433},
  year = {2025},
  publisher = {Elsevier},
  doi = {10.1016/j.nima.2025.170433},
  url = {https://doi.org/10.1016/j.nima.2025.170433}
}

@misc{Yeh2026,
  title = {{TITAN mass measurements of neutron-rich Cs, Ba and r-process lanthanide abundances}},
  author = {Yeh, T.-H. and Cardona, J. D. and Wang, Y. and Ash, J. and Ashrafkhani, B. and Belosovic, I. and Bergmann, J. and Dunling, E. and Egoriti, L. and Gelinas, G. and Gwinner, G. and Hockenbery, Z. and Izzo, C. and Jacobs, A. and Kakkar, S. and Kootte, B. and Lykiardopoulou, E. M. and Murb{\"o}ck, T. and Mollaebrahimi, A. and Ridley, A. and Paul, S. F. and Porter, W. S. and Reiter, M. P. and Ringuette, J. and Simpson, R. and Walls, C. and Mumpower, M. R. and Vassh, N. and Kwiatkowski, A. A.},
  eprint = {2608.05476},
  archivePrefix = {arXiv},
  primaryClass = {nucl-ex},
  year = {2026}
}

@article{Rochman2025,
  title = {{TENDL-astro: A new nuclear data set for astrophysics interest}},
  author = {Rochman, D. and Koning, A. and Goriely, S. and Hilaire, S.},
  journal = {Nucl. Phys. A},
  volume = {1053},
  pages = {122951},
  year = {2025},
  publisher = {Elsevier},
  doi = {10.1016/j.nuclphysa.2024.122951},
  url = {https://doi.org/10.1016/j.nuclphysa.2024.122951}
}

@article{Kimura2026,
  title = {{New Ground State in $^{149}$La Removes Two-Neutron-Separation-Energy Anomaly in Lanthanum Isotopes}},
  author = {Kimura, S. and Wada, M. and Haba, H. and Hirayama, Y. and Ishiyama, H. and Ito, Y. and Niwase, T. and Rosenbusch, M. and Schury, P. and Ueno, H. and Watanabe, Y. X. and Yamanouchi, Y.},
  journal = {Phys. Rev. Lett.},
  volume = {136},
  issue = {23},
  pages = {232501},
  year = {2026},
  month = {6},
  publisher = {American Physical Society},
  doi = {10.1103/gvxl-vxd4}
}

@article{Liu2026,
  title = {{Precise mass measurement of the $^{149}\mathrm{La}\text{\ensuremath{-}}^{149}\mathrm{Ce}\text{\ensuremath{-}}^{149}\mathrm{Pr}$ isobaric chain}},
  author = {Liu, B. and Brodeur, M. and Clark, J. A. and Ray, D. and Savard, G. and Valverde, A. A. and Burdette, D. P. and Houff, A. M. and Mitra, A. and Morgan, G. E. and Orford, R. and Porter, W. S. and Quick, C. and Rivero, F. and Sharma, K. S. and Varriano, L.},
  journal = {Phys. Rev. C},
  volume = {114},
  issue = {4},
  pages = {044322},
  numpages = {6},
  year = {2026},
  month = {Oct},
  publisher = {American Physical Society},
  doi = {10.1103/vx4j-hdzg},
  url = {https://link.aps.org/doi/10.1103/vx4j-hdzg}
}

@article{Arnould2007,
  author  = {Arnould, M. and Goriely, S. and Takahashi, K.},
  title   = {The r-process of stellar nucleosynthesis: Astrophysics and
             nuclear physics achievements and mysteries},
  journal = {Phys. Rep.},
  volume  = {450},
  pages   = {97--213},
  year    = {2007},
  doi     = {10.1016/j.physrep.2007.06.002}
}

@article{Reichert2023,
  title = {{The nuclear reaction network WinNet}},
  author = {Reichert, M. and Winteler, C. and Korobkin, O. and Arcones, A. and Bliss, J. and Eichler, M. and Frischknecht, U. and Fr{\"o}hlich, C. and Hirschi, R. and Jacobi, M. and Kuske, J. and Mart{\'i}nez-Pinedo, G. and Martin, D. and Mocelj, D. and Rauscher, T. and Thielemann, F.-K.},
  journal = {Astrophys. J. Suppl. Ser.},
  volume = {268},
  number = {2},
  pages = {66},
  year = {2023},
  doi = {10.3847/1538-4365/acf033},
  url = {https://doi.org/10.3847/1538-4365/acf033}
}

@article{Freiburghaus1999,
  title = {{The astrophysical r-process: A comparison of calculations following adiabatic expansion with classical calculations based on neutron densities and temperatures}},
  author = {Freiburghaus, C. and Rembges, J.-F. and Rauscher, T. and Kolbe, E. and Thielemann, F.-K. and Kratz, K.-L. and Pfeiffer, B. and Cowan, J. J.},
  journal = {Astrophys. J.},
  volume = {516},
  number = {1},
  pages = {381--398},
  year = {1999},
  doi = {10.1086/307072},
  url = {https://doi.org/10.1086/307072}
}

@article{VILEN2020source,
  title = {{A new off-line ion source facility at IGISOL}},
  author = {Vil{\'e}n, M. and Canete, L. and Cheal, B. and Giatzoglou, A. and de Groote, R. and de Roubin, A. and Eronen, T. and Geldhof, S. and Jokinen, A. and Kankainen, A. and Moore, I. D. and Nesterenko, D. A. and Penttil{\"a}, H. and Pohjalainen, I. and Reponen, M. and Rinta-Antila, S.},
  journal = {Nucl. Instrum. Methods Phys. Res. B},
  volume = {463},
  pages = {382--383},
  year = {2020},
  publisher = {Elsevier},
  doi = {10.1016/j.nimb.2019.04.051},
  url = {https://doi.org/10.1016/j.nimb.2019.04.051}
}

@article{Jaries2025,
  title = {{Prominent bump in the two-neutron separation energies of neutron-rich lanthanum isotopes revealed by high-precision mass spectrometry}},
  author = {Jaries, A. and Stryjczyk, M. and Kankainen, A. and Eronen, T. and Beliuskina, O. and Dickel, T. and Flayol, M. and Ge, Z. and Hukkanen, M. and Mougeot, M. and Nikas, S. and Pohjalainen, I. and Raggio, A. and Reponen, M. and Ruotsalainen, J. and Virtanen, V.},
  journal = {Phys. Rev. Lett.},
  volume = {134},
  issue = {4},
  pages = {042501},
  year = {2025},
  month = {1},
  publisher = {American Physical Society},
  doi = {10.1103/PhysRevLett.134.042501},
  url = {https://link.aps.org/doi/10.1103/PhysRevLett.134.042501}
}

@misc{Opendata,
    author = {Simon Rausch and Anu Kankainen and Natalia Ambrosio-Macias and Laetitia Canete and Saikumar Chinthakayala and Tommi Eronen and Zhuang Ge and Iain Moore and Prince {Shaheen Parvez} and Mikael Reponen and others},
    title = {{JYFL-ACCLAB-I338: Mass measurements of neutron-rich barium isotopes for the r-process and probing the evolution of nuclear structure}},
    howpublished = {\url{https://doi.org/10.23729/fd-d872bb1b-cf19-37f3-aacf-c0f5a94563fa}},
    month = {11},
    year = {2026},
    note = {{University of Jyväskylä}}
}

@article{Knoebel2016,
  title = {{New results from isochronous mass measurements of neutron-rich uranium fission fragments with the FRS-ESR-facility at GSI}},
  author = {Kn{\"o}bel, R. and Diwisch, M. and Geissel, H. and Litvinov, Yu. A. and Patyk, Z. and Pla{\ss}, W. R. and Scheidenberger, C. and Sun, B. and Weick, H. and Bosch, F. and Boutin, D. and Chen, L. and Dimopoulou, C. and Dolinskii, A. and Franczak, B. and Franzke, B. and Hausmann, M. and Kozhuharov, C. and Kurcewicz, J. and Litvinov, S. A. and Mato{\v{s}}, M. and Mazzocco, M. and M{\"u}nzenberg, G. and Nakajima, S. and Nociforo, C. and Nolden, F. and Ohtsubo, T. and Ozawa, A. and Stadlmann, J. and Steck, M. and Suzuki, T. and Walker, P. M. and Winkler, M. and Yamaguchi, T.},
  journal = {Eur. Phys. J. A},
  volume = {52},
  number = {5},
  pages = {138},
  year = {2016},
  doi = {10.1140/epja/i2016-16138-6},
  url = {https://doi.org/10.1140/epja/i2016-16138-6}
}

@article{Eliseev2014,
  title = {{A phase-imaging technique for cyclotron-frequency measurements}},
  author = {Eliseev, S. and Blaum, K. and Block, M. and D{\"o}rr, A. and Droese, C. and Eronen, T. and Goncharov, M. and H{\"o}cker, M. and Ketter, J. and {Minaya Ramirez}, E. and Nesterenko, D. A. and Novikov, Yu. N. and Schweikhard, L.},
  journal = {Appl. Phys. B},
  volume = {114},
  number = {1--2},
  pages = {107--128},
  year = {2014},
  doi = {10.1007/s00340-013-5621-0},
  url = {https://doi.org/10.1007/s00340-013-5621-0}
}

@article{Moore2013,
  title = {{Towards commissioning the new IGISOL-4 facility}},
  author = {Moore, I. D. and Eronen, T. and Gorelov, D. and Hakala, J. and Jokinen, A. and Kankainen, A. and Kolhinen, V. S. and Koponen, J. and Penttil{\"a}, H. and Pohjalainen, I. and Reponen, M. and Rissanen, J. and Saastamoinen, A. and Rinta-Antila, S. and Sonnenschein, V. and {\"A}yst{\"o}, J.},
  journal = {Nucl. Instrum. Methods Phys. Res. B},
  volume = {317},
  pages = {208--213},
  year = {2013},
  doi = {10.1016/j.nimb.2013.06.036},
  url = {https://doi.org/10.1016/j.nimb.2013.06.036}
}

@article{Eronen2012,
  title = {{JYFLTRAP: a Penning trap for precision mass spectroscopy and isobaric purification}},
  author = {Eronen, T. and Kolhinen, V. S. and Elomaa, V.-V. and Gorelov, D. and Hager, U. and Hakala, J. and Jokinen, A. and Kankainen, A. and Karvonen, P. and Kopecky, S. and Moore, I. D. and Penttil{\"a}, H. and Rahaman, S. and Rinta-Antila, S. and Rissanen, J. and Saastamoinen, A. and Szerypo, J. and Weber, C. and {\"A}yst{\"o}, J.},
  journal = {Eur. Phys. J. A},
  volume = {48},
  number = {4},
  pages = {46},
  year = {2012},
  doi = {10.1140/epja/i2012-12046-1},
  url = {https://doi.org/10.1140/epja/i2012-12046-1}
}

@article{Hukkanen2023,
  title = {{Odd-odd neutron-rich rhodium isotopes studied with the double Penning trap JYFLTRAP}},
  author = {Hukkanen, M. and Ryssens, W. and Ascher, P. and Bender, M. and Eronen, T. and Gr{\'e}vy, S. and Kankainen, A. and Stryjczyk, M. and {Al Ayoubi}, L. and Ayet, S. and Beliuskina, O. and Delafosse, C. and Gins, W. and Gerbaux, M. and Husson, A. and Jokinen, A. and Nesterenko, D. A. and Pohjalainen, I. and Reponen, M. and Rinta-Antila, S. and de Roubin, A. and Weaver, A. P.},
  journal = {Phys. Rev. C},
  volume = {107},
  issue = {1},
  pages = {014306},
  year = {2023},
  doi = {10.1103/PhysRevC.107.014306},
  url = {https://link.aps.org/doi/10.1103/PhysRevC.107.014306}
}

@article{Vilen2018,
  title = {{Precision mass measurements on neutron-rich rare-earth isotopes at JYFLTRAP: Reduced neutron pairing and implications for r-process calculations}},
  author = {Vil{\'e}n, M. and Kelly, J. M. and Kankainen, A. and Brodeur, M. and Aprahamian, A. and Canete, L. and Eronen, T. and Jokinen, A. and Kuta, T. and Moore, I. D. and Mumpower, M. R. and Nesterenko, D. A. and Penttil{\"a}, H. and Pohjalainen, I. and Porter, W. S. and Rinta-Antila, S. and Surman, R. and Voss, A. and {\"A}yst{\"o}, J.},
  journal = {Phys. Rev. Lett.},
  volume = {120},
  issue = {26},
  pages = {262701},
  year = {2018},
  doi = {10.1103/PhysRevLett.120.262701},
  url = {https://link.aps.org/doi/10.1103/PhysRevLett.120.262701}
}

@article{Vilen2020,
  title = {{Exploring the mass surface near the rare-earth abundance peak via precision mass measurements at JYFLTRAP}},
  author = {Vil{\'e}n, M. and Kelly, J. M. and Kankainen, A. and Brodeur, M. and Aprahamian, A. and Canete, L. and de Groote, R. P. and de Roubin, A. and Eronen, T. and Jokinen, A. and Moore, I. D. and Mumpower, M. R. and Nesterenko, D. A. and O'Brien, J. and {Pardo Perdomo}, A. and Penttil{\"a}, H. and Reponen, M. and Rinta-Antila, S. and Surman, R.},
  journal = {Phys. Rev. C},
  volume = {101},
  issue = {3},
  pages = {034312},
  year = {2020},
  doi = {10.1103/PhysRevC.101.034312},
  url = {https://link.aps.org/doi/10.1103/PhysRevC.101.034312}
}

@article{Virtanen2025RFQ,
  title = {{Miniaturised cooler-buncher for reduction of longitudinal emittance at IGISOL}},
  author = {Virtanen, V. A. and Eronen, T. and Kankainen, A. and Beliuskina, O. and Campbell, P. and Delaplanche, R. and Ge, Z. and de Groote, R. P. and Hukkanen, M. and Jaries, A. and Kronholm, R. and Moore, I. D. and Raggio, A. and de Roubin, A. and Ruotsalainen, J. and Schuh, M.},
  journal = {Nucl. Instrum. Methods Phys. Res. A},
  volume = {1072},
  pages = {170186},
  year = {2025},
  doi = {10.1016/j.nima.2024.170186},
  url = {https://doi.org/10.1016/j.nima.2024.170186}
}

@article{Orford2018PRL,
  title = {{Precision mass measurements of neutron-rich neodymium and samarium isotopes and their role in understanding rare-earth peak formation}},
  author = {Orford, R. and Vassh, N. and Clark, J. A. and McLaughlin, G. C. and Mumpower, M. R. and Savard, G. and Surman, R. and Aprahamian, A. and Buchinger, F. and Burkey, M. T. and Gorelov, D. A. and Hirsh, T. Y. and Klimes, J. W. and Morgan, G. E. and Nystrom, A. and Sharma, K. S.},
  journal = {Phys. Rev. Lett.},
  volume = {120},
  issue = {26},
  pages = {262702},
  year = {2018},
  doi = {10.1103/PhysRevLett.120.262702},
  url = {https://link.aps.org/doi/10.1103/PhysRevLett.120.262702}
}

@article{Orford2020PIICR,
  title = {{Improving the measurement sensitivity of the Canadian Penning Trap mass spectrometer through PI-ICR}},
  author = {Orford, R. and Clark, J. A. and Savard, G. and Aprahamian, A. and Buchinger, F. and Burkey, M. T. and Gorelov, D. A. and Klimes, J. W. and Morgan, G. E. and Nystrom, A. and Porter, W. S. and Ray, D. and Sharma, K. S.},
  journal = {Nucl. Instrum. Methods Phys. Res. B},
  volume = {463},
  pages = {491--495},
  year = {2020},
  doi = {10.1016/j.nimb.2019.04.016},
  url = {https://doi.org/10.1016/j.nimb.2019.04.016}
}

@article{Horowitz2019,
  title = {{r-process nucleosynthesis: connecting rare-isotope beam facilities with the cosmos}},
  author = {Horowitz, C. J. and Arcones, A. and C{\^o}t{\'e}, B. and Dillmann, I. and Nazarewicz, W. and Roederer, I. U. and Schatz, H. and Aprahamian, A. and Atanasov, D. and Bauswein, A. and Beers, T. C. and Bliss, J. and Brodeur, M. and Clark, J. A. and Frebel, A. and Foucart, F. and Hansen, C. J. and Just, O. and Kankainen, A. and McLaughlin, G. C. and Kelly, J. M. and Liddick, S. N. and Lee, D. M. and Lippuner, J. and Martin, D. and Mendoza-Temis, J. and Metzger, B. D. and Mumpower, M. R. and Perdikakis, G. and Pereira, J. and O'Shea, B. W. and Reifarth, R. and Rogers, A. M. and Siegel, D. M. and Spyrou, A. and Surman, R. and Tang, X. and Uesaka, T. and Wang, M.},
  journal = {J. Phys. G},
  volume = {46},
  number = {8},
  pages = {083001},
  year = {2019},
  doi = {10.1088/1361-6471/ab0849},
  url = {https://doi.org/10.1088/1361-6471/ab0849}
}

@article{Bucher2016,
  title = {{Direct evidence of octupole deformation in neutron-rich $^{144}$Ba}},
  author = {Bucher, B. and Zhu, S. and Wu, C. Y. and Janssens, R. V. F. and Cline, D. and Hayes, A. B. and Albers, M. and Ayangeakaa, A. D. and Butler, P. A. and Campbell, C. M. and Carpenter, M. P. and Chiara, C. J. and Clark, J. A. and Crawford, H. L. and Cromaz, M. and David, H. M. and Dickerson, C. and Gregor, E. T. and Harker, J. and Hoffman, C. R. and Kay, B. P. and Kondev, F. G. and Korichi, A. and Lauritsen, T. and Macchiavelli, A. O. and Pardo, R. C. and Richard, A. and Riley, M. A. and Savard, G. and Scheck, M. and Seweryniak, D. and Smith, M. K. and Vondrasek, R. and Wiens, A.},
  journal = {Phys. Rev. Lett.},
  volume = {116},
  issue = {11},
  pages = {112503},
  year = {2016},
  doi = {10.1103/PhysRevLett.116.112503},
  url = {https://link.aps.org/doi/10.1103/PhysRevLett.116.112503}
}

@article{Cyburt2010,
  title = {{The JINA REACLIB database: its recent updates and impact on type-I X-ray bursts}},
  author = {Cyburt, R. H. and Amthor, A. M. and Ferguson, R. and Meisel, Z. and Smith, K. and Warren, S. and Heger, A. and Hoffman, R. D. and Rauscher, T. and Sakharuk, A. and Schatz, H. and Thielemann, F.-K. and Wiescher, M.},
  journal = {Astrophys. J. Suppl. Ser.},
  volume = {189},
  number = {1},
  pages = {240},
  year = {2010},
  doi = {10.1088/0067-0049/189/1/240},
  url = {https://doi.org/10.1088/0067-0049/189/1/240}
}
\end{document}